\documentclass[english, twocolumn]{openjournal}

\usepackage[utf8]{inputenc}
\usepackage[english]{babel}

\makeatletter
\let\@language\relax
\makeatother

\usepackage{amsmath}
\usepackage{amssymb}
\usepackage{amsfonts}
\usepackage{textgreek}
\usepackage{tensind}
\usepackage{rotating}
\tensordelimiter{?}

\usepackage[table]{xcolor} 
\definecolor{linkcolor}{rgb}{0.0,0.3,0.5}
\DeclareGraphicsExtensions{.bmp,.png,.jpg,.pdf}
\usepackage{booktabs}

\usepackage{verbatim}
\usepackage{soul}

\usepackage{hyperref}
\hypersetup{
	unicode, 
	colorlinks=true,
	linkcolor=linkcolor,
	citecolor=linkcolor,
	filecolor=linkcolor,
	urlcolor=linkcolor,
}
\usepackage{orcidlink}

\addto\captionsenglish{}
\graphicspath{ {./figures/} }

\makeatletter
\clo@superscriptaddress
\def\frontmatter@title@below{\vspace*{34.145pt}}
\makeatother

\begin{document}
	\title[GUIBRUSHR]{GUIBRUSHR - A comprehensive tool to characterize exoplanet atmospheres at different spectroscopic resolutions and with a multi-instrument approach}

	\altaffiltext{$\odot$}{These authors contributed equally to this work.}
	
	\author{Francesco Amadori\orcidlink{0000-0003-1316-1033}\altaffilmark{$\odot$}}
	\email{francesco.amadori@inaf.it}
	\email{francesco.amadori.97.astro@gmail.com}
	\affiliation{INAF -- Osservatorio Astrofisico di Torino, via Osservatorio 20, 10025, Pino Torinese, Italy}
	\affiliation{Dipartimento di Fisica, Università degli Studi di Torino, via Pietro Giuria 1, I-10125, Torino, Italy}
	
	\author{Paolo Giacobbe\orcidlink{0000-0001-7034-7024}\altaffilmark{$\odot$}}
	\email{paolo.giacobbe@inaf.it}
	\affiliation{INAF -- Osservatorio Astrofisico di Torino, via Osservatorio 20, 10025, Pino Torinese, Italy}
	
	\author{Matteo Brogi\orcidlink{0000-0002-7704-0153}}
	\affiliation{Dipartimento di Fisica, Università degli Studi di Torino, via Pietro Giuria 1, I-10125, Torino, Italy}
	\affiliation{INAF -- Osservatorio Astrofisico di Torino, via Osservatorio 20, 10025, Pino Torinese, Italy}
	
	\author{Patricio E. Cubillos\orcidlink{0000-0002-1347-2600}}
	\affiliation{Space Research Institute, Austrian Academy of Sciences, Schmiedlstrasse 6, A-8042, Graz, Austria}
	\affiliation{INAF -- Osservatorio Astrofisico di Torino, via Osservatorio 20, 10025, Pino Torinese, Italy}
	
	\author{Alessia di Paola\orcidlink{0009-0007-4446-7664}}
	\affiliation{INAF -- Osservatorio Astrofisico di Torino, via Osservatorio 20, 10025, Pino Torinese, Italy}
	\affiliation{Dipartimento di Fisica, Università degli Studi di Torino, via Pietro Giuria 1, I-10125, Torino, Italy}
	
	\author{Mario Basilicata\orcidlink{0009-0007-3012-1072}}
    \affiliation{INAF -- Osservatorio Astronomico di Brera, Via E. Bianchi 46, 23807, Merate, Italy}
    
    \author{Federico Biassoni\orcidlink{0000-0001-9113-3906}}
    \affiliation{INAF -- Osservatorio Astronomico di Brera, Via E. Bianchi 46, 23807, Merate, Italy}
    
    \author{Aldo Stefano Bonomo\orcidlink{0000-0002-6177-198X}}
    \affiliation{INAF -- Osservatorio Astrofisico di Torino, via Osservatorio 20, 10025, Pino Torinese, Italy}
    
    \author{Francesco Borsa\orcidlink{0000-0003-4830-0590}}
    \affiliation{INAF -- Osservatorio Astronomico di Brera, Via E. Bianchi 46, 23807, Merate, Italy}

    \author{Mattia Claudio D'Arpa\orcidlink{0009-0004-5914-7274}}
    \affiliation{INAF -- Osservatorio Astronomico di Palermo, Piazza del Parlamento 1, I-90134, Palermo, Italy}
    
    \author{Gloria Guilluy\orcidlink{0000-0002-1259-2678}}
    \affiliation{INAF -- Osservatorio Astrofisico di Torino, via Osservatorio 20, 10025, Pino Torinese, Italy}
    
    \author{Michael R. Line\orcidlink{0000-0002-2338-476X}}
    	\affiliation{School of Earth and Space Exploration, Arizona State University, 781 Terrace Mall, Tempe, AZ, 85287, USA}
    
    \author{Monica Rainer\orcidlink{0000-0002-8786-2572}}
    \affiliation{INAF -- Osservatorio Astronomico di Brera, Via E. Bianchi 46, 23807, Merate, Italy}
    
    \author{Peter C. B. Smith\orcidlink{0000-0002-9946-5259}}
    	\affiliation{School of Earth and Space Exploration, Arizona State University, 781 Terrace Mall, Tempe, AZ, 85287, USA}
    
    \author{Alessandro Sozzetti\orcidlink{0000-0002-7504-365X}}
    \affiliation{INAF -- Osservatorio Astrofisico di Torino, via Osservatorio 20, 10025, Pino Torinese, Italy}
    
    \author{Tiziano Zingales\orcidlink{0000-0001-6880-5356}}
    \affiliation{Dipartimento di Fisica e Astronomia, Università di Padova, Vicolo dell'Osservatorio 2, 35122, Padova, Italy}
    \affiliation{INAF -- Osservatorio Astronomico di Padova, Vicolo dell'Osservatorio 5, 35122, Padova, Italy}

	\begin{abstract}
		The composition of exoplanetary atmospheres contains important clues about planet formation, evolution, and potential habitability. By observing these atmospheres at different wavelengths and orbital phases, we can reveal the chemical composition, thermal structure, and physical processes occurring in these distant worlds. The ability to retrieve atmospheric properties from spectroscopic data has rapidly developed with the advancement of observational capabilities and data analysis techniques.		
		Ground-based high-resolution spectroscopy with optical and nIR échelle spectrographs and space-based low-resolution spectrophotometry provide complementary information thanks to their sensitivity to different atmospheric depths.		
		Atmospheric characterization requires multiple, separate, sophisticated numerical tools that rely on common frameworks such as spectral processing pipelines for handling telluric and stellar contamination on HR datasets, radiative transfer codes, and Bayesian inference methods. However, retrieval frameworks that account for the different spectral content and analysis steps of space- and ground-based observations are still scarce. Here we present and validate \texttt{GUIBRUSHR} (Graphic User Interface for Bayesian Retrieval Using Spectroscopy at High Resolution), a module-based tool aimed at unifying data analysis and atmospheric retrievals, including HR-specific steps such as telluric line removal and cross-correlation function analysis. \texttt{GUIBRUSHR} is designed with a modular architecture intended to facilitate extension to current and upcoming instruments such as ANDES@ELT and ARIEL.
	\end{abstract}
	
	
	\section{Introduction}\label{sec1}

        Since the pioneering detections of exoplanetary atmospheres with the Spitzer and Hubble Space Telescope (HST), recovering physical information about the chemical composition and thermal structure of exoplanetary atmospheres has been a central goal of the field \citep{Rasio1996,Seager2000,Madhusudhan2009,Benneke2012,Seager2010,Madhusudhan2019}. Atmospheric retrieval, the inverse-modeling technique that combines radiative transfer calculations with Bayesian inference to constrain atmospheric properties from observed spectra, has become the standard approach to extract this information. This has led to a growing number of retrieval frameworks being developed to meet the increasing volume and quality of spectroscopic data \citep[e.g.,][]{Molliere2019,Cubillos2021}.
        
        Most of these frameworks, however, have been developed for space-based, low-resolution (LR) observations.
        Two publicly available frameworks, \texttt{petitRADTRANS} \citep{Nasedkin2024} and \texttt{POSEIDON} \citep{MacDonald2017, Wang2025}, can also perform retrievals on high-resolution (HR) datasets. Ground-based HR datasets require dedicated upstream processing that is usually carried out with separate, specialized codes. A unified tool that integrates the full analysis chain (from spectral processing through cross-correlation diagnostics to multi-resolution Bayesian retrieval) within a single, documented environment is thus highly desirable.
        
\begin{figure*}
    		\centering
    		\includegraphics[width=\textwidth]{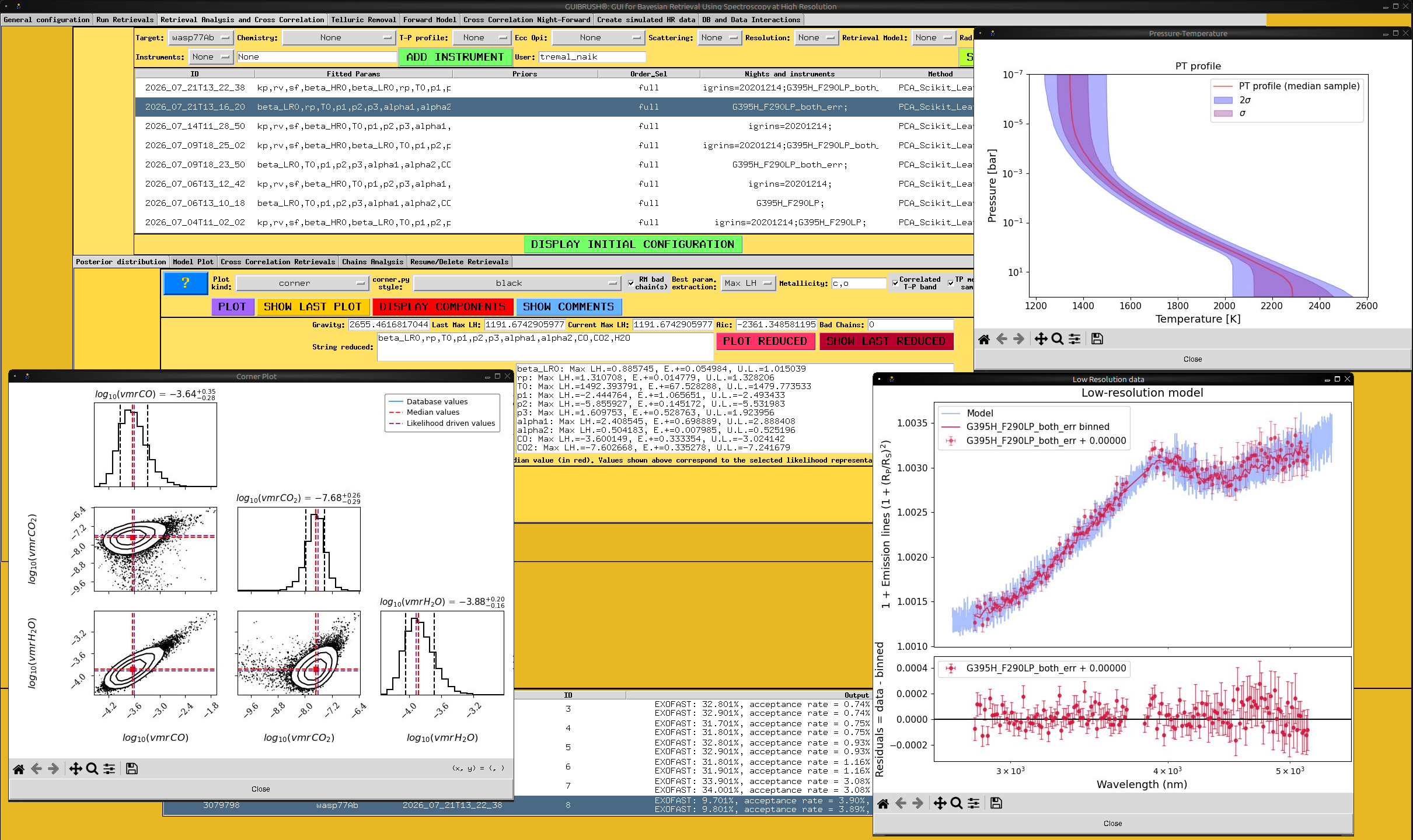}
    		\caption{Screenshot of \texttt{GUIBRUSHR}, illustrating the tab-based structure of the interface (top bar), which guides the user through the full analysis pipeline in order: \textit{General configuration}, for setting up the tool itself (paths, default settings); \textit{Run Retrievals}, where a new atmospheric retrieval is configured from scratch and launched; \textit{Retrieval Analysis and Cross Correlation}, shown here, for inspecting the results of previously run or ongoing retrievals (posterior distributions, best-fit spectra, pressure-temperature profiles, and likelihood diagnostics); \textit{Telluric Removal}, for configuring and running the designed algorithm for removing telluric and stellar contamination from ground-based HR data; \textit{Forward Model}, for manually computing and visualizing a model spectrum for a given set of atmospheric parameters, independent of any retrieval; \textit{Cross Correlation Night-Forward}, for running cross-correlation analysis of a given observing night against forward models; \textit{Create simulated HR data}, for generating synthetic HR observations; and \textit{DB and Data Interactions}, for managing the targets, instruments, and other entries stored in the underlying database.
            }
    		\label{fig:analysis}
    	\end{figure*}

\begin{figure*}
    		\centering
    		\includegraphics[width=\textwidth]{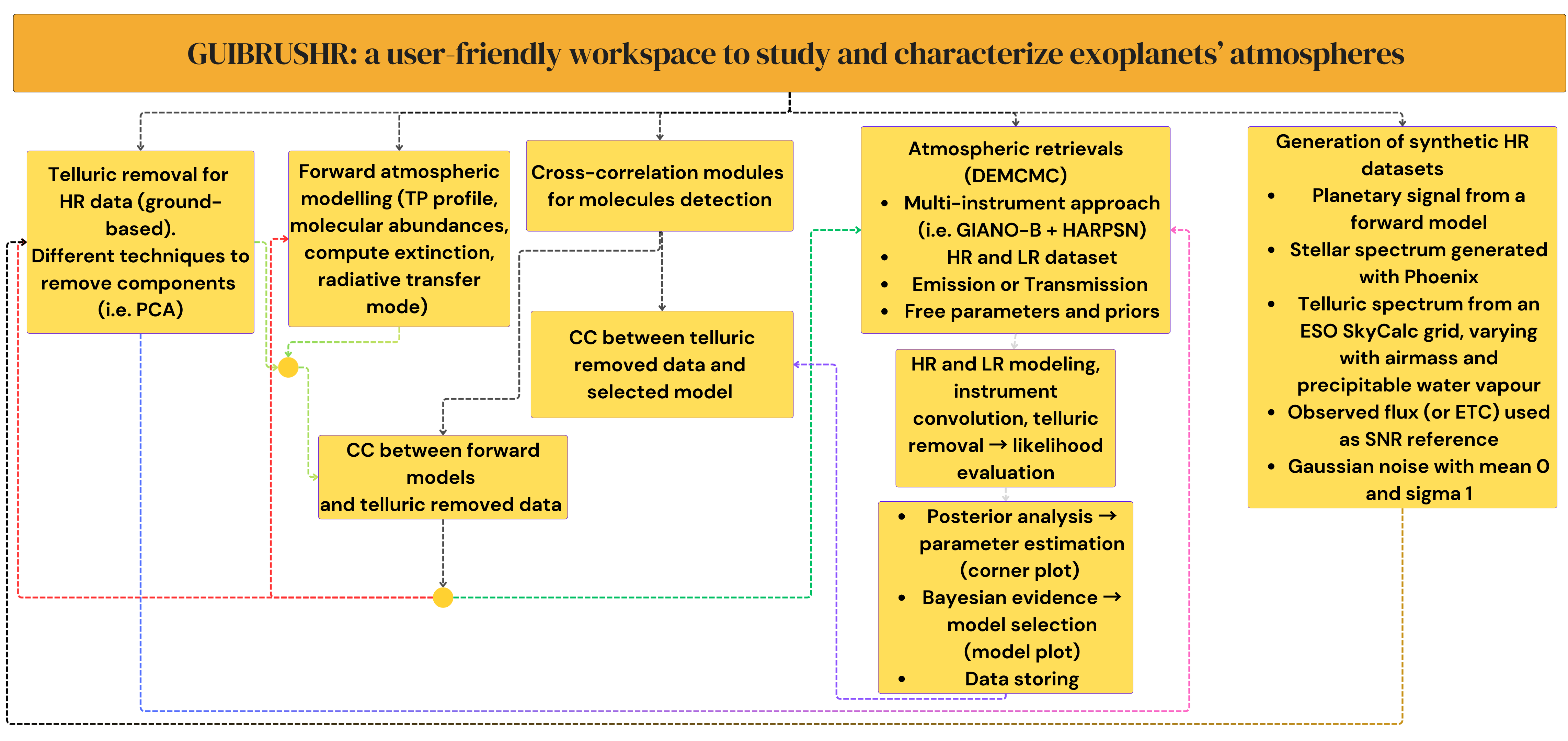}
    		\caption{Flowchart of the \texttt{GUIBRUSHR} pipeline: from telluric removal and forward atmospheric modeling, through cross-correlation (CC) for molecular detection, to Bayesian atmospheric retrievals supporting multi-instrument HR and LR data analysis. Lines are colored differently just to make the path easier to follow. For the reduction of HR datasets, we use the \href{https://www.ict.inaf.it/gitlab/guibrushr/datareductiongianob}{Data Reduction Tool} \citep{amadori_drt_zenodo}, originally developed for Giano-b and later extended to other HR instruments.}
    		\label{fig:flow}
    	\end{figure*}

        Here we present \texttt{GUIBRUSHR} (Graphic User Interface for Bayesian Retrieval Using Spectroscopy at High Resolution, Fig.~\ref{fig:analysis},~\ref{fig:flow}), a comprehensive Python tool designed to address these needs. Our aim is not only to bring HR data into the retrieval process in a homogeneous and reproducible way, but also to provide the diagnostics and modeling options needed to exploit HR and LR observations to their full, complementary potential. To our knowledge, \texttt{GUIBRUSHR} is the first tool to combine telluric removal, cross-correlation analysis, and multi-resolution Bayesian retrieval within a single graphical interface backed by a local database. This removes the need to coordinate separate scripts and configuration files across the analysis chain. \texttt{GUIBRUSHR} provides an end-to-end framework for atmospheric characterization of exoplanets, supporting HR and LR datasets both separately and in combination, with support for multiple spectrographs.
         
        \texttt{GUIBRUSHR} is publicly available under the GNU General Public License v3.0 and is designed to be flexible and scalable to current and upcoming instruments and missions such as ANDES@ELT and ARIEL. The users may refer to the manual for a continuously updated source: \url{https://www.ict.inaf.it/gitlab/guibrushr/guibrushr/-/blob/main/GUIBRUSHR_Manual.pdf}.
        
        This design is dictated by the complementary nature of the two observing regimes that \texttt{GUIBRUSHR} targets, and by the specific requirements that each of them places on the analysis; we summarize both in the remainder of this section.
        
        Ground-based high-resolution (HR, R$>$25000) spectroscopy with échelle spectrographs (e.g., IGRINS, Giano-b, CRIRES+, CARMENES, NIRPS) has opened a crucial window on exoplanetary atmosphere characterization.
        Atmospheric species produce thousands to billions of narrow absorption lines that can blend and attenuate each other, and the ability to resolve and disentangle these overlapping features depends critically on the instrument's resolving power $R = \lambda / \Delta\lambda$. At HR, individual line cores are resolved, enabling the identification of spectral features unique to each molecular species. This is particularly important for secondary absorbers (trace gases such as NH$_3$, HCN, or H$_2$S) that would otherwise be hidden within the blended features of primary species (the dominant opacity sources such as H$_2$O and CO) \citep{Gandhi2020, Madhusudhan2012}. Furthermore, line cores form at lower pressures than the line wings and the continuum. Since HR spectra are normalized to the continuum, the signal is the contrast of the resolved cores against it, which makes HR spectroscopy more sensitive than LR spectroscopy to the upper layers. It may, in principle, detect molecular signatures even when clouds obscure the lower atmospheric regions \citep{Gandhi2020clouds, Hood2020}.
        
        These advantages, however, come at a price. Ground-based HR spectra are dominated by the Earth's own atmosphere and by the host star, whose imprints are orders of magnitude stronger than the planetary signal, and the way in which this signal is recovered shapes every step of the HR analysis. At high resolution, the planetary signal can be disentangled from quasi-stationary stellar and telluric contributions using cross-correlation techniques, thanks to the Doppler shift induced by the planet's orbital motion \citep{Brogi2012, deKok2013, Giacobbe2021}. However, individual molecular lines cannot be discerned by visual inspection of the spectrum, as planetary signatures are typically several times weaker than the combined noise from stellar and telluric contributions. Cross-correlation overcomes this limitation by combining information from numerous spectral lines simultaneously, producing a correlation signal that peaks at the planet's radial velocity when the model matches the observed molecular signature. HR observations also require dedicated pre-processing steps, including telluric line removal via algorithms such as Principal Component Analysis \citep{Pearson1901, Hotelling1933}, masking of contaminated spectral channels, and continuum normalization. Consequently, these steps strip the absolute flux information from the data along with the atmospheric contamination, preserving only relative absorptions between spectral features. As a result, HR spectroscopy alone generally lacks an absolute continuum anchor. Nevertheless, the normalized spectra retain the information in the contrast between the line cores and the continuum, in the contrast between different lines, and in the shape of the resolved part of each line, whose extent depends on the physical parameters of each planet. This information constrains both the relative and the absolute molecular abundances \citep{Brogi2019}, in a similar way to how stellar abundances are derived by normalizing the observed spectra and then using the line strengths relative to the continuum \citep[e.g.,][]{Gray2005}.%

        Space-based low-resolution (LR, $R < 4\,000$) spectrophotometry, particularly with the James Webb Space Telescope (JWST), provides significantly higher signal-to-noise ratios by collecting more photons per spectral channel, and is free from the telluric absorption and airglow contamination that affect ground-based observations. Crucially, LR observations from space preserve the level of the planetary continuum relative to the star, which constrains the cloud opacity and the overall spectral slope \citep{August2023}. LR, however, can make it more challenging to disentangle overlapping absorption bands, an area where HR spectroscopy's ability to resolve individual lines offers a complementary advantage. Resolving individual lines also gives access to species whose features are weak or blended at LR and to line cores that form at low pressures. HR observations have thus detected many atomic and molecular species in ultra-hot Jupiters and traced absorption up to the upper atmosphere \citep[e.g.,][]{Prinoth2022, Pelletier2023, Maguire2023}. The pressures constrained by HR and LR data depend on the atmosphere and on the spectral range, and can be compared case by case with the contribution functions of the model (see Section~\ref{sect:HRret} for WASP-77Ab).
         
        The combination of HR and LR datasets within a single retrieval framework was identified early on as a powerful strategy to overcome the limitations of either technique alone \citep{Brogi2017}. HR data breaks the abundance degeneracies that affect LR retrievals, while LR data retains the level of the continuum relative to the star, which is lost when HR spectra are normalized. Both datasets constrain the absolute abundances. For WASP-77Ab, the IGRINS data alone give uncertainties on the H$_2$O abundance and on the metallicity comparable to or smaller than those from the NIRSpec data alone (Tables~\ref{tab:rethr} and \ref{tab:retlr}).
        An early demonstration of this approach was provided by \cite{Gandhi2019}, who developed the HyDRA-H retrieval code and applied it to the hot Jupiter HD 209458b, jointly fitting HST/WFC3 and Spitzer/IRAC photometry with CRIRES/VLT observations at 2.3 $\mu$m and obtaining tighter constraints on chemical abundances and the thermal profile than either dataset alone. More recently, \cite{Smith2024} combined IGRINS and JWST/NIRSpec observations of the hot Jupiter WASP-77Ab, obtaining tighter constraints on the atmospheric composition than either dataset individually.

        Despite these advances, current HR retrieval frameworks generally assume that the upstream data analysis (telluric removal, spectral masking, and related processing) has already been performed externally. This separation introduces practical complications: ensuring consistency between the processing applied to the data and the treatment of the model (e.g., applying the same PCA matrix to the synthetic spectrum), managing intermediate data products across different tools, and maintaining reproducibility when analysis choices are spread across independent scripts and configuration files. Furthermore, the tunable nature of the algorithms responsible for the initial data processing (e.g., correction of the Earth's absorption), as well as the need for visual diagnostics at these early stages, can often hamper or otherwise slow down the analysis of HR data. \texttt{GUIBRUSHR} directly addresses the tunability and visual-diagnostic requirements noted above.
        
        This paper is structured as follows. Section~\ref{sect:overview} to ~\ref{sect:synth_HR} provide an overview of \texttt{GUIBRUSHR}, describing its architecture, main modules, and the algorithms implemented for each analysis step. Section~\ref{sect:validation} presents the validation of the tool through the atmospheric characterization of the hot Jupiter WASP-77Ab, using high-resolution IGRINS/Gemini South data \citep{Line2021} and low-resolution JWST/NIRSpec data \citep{August2023}. The validation covers three retrieval configurations (HR-only, LR-only, and combined HR+LR), comparing the results with the published analyses by \cite{Line2021}, \cite{August2023}, and \cite{Smith2024}. Section~\ref{sec:conclusions} summarizes our conclusions and outlines planned future developments. Table~\ref{tab:appendixC} from appendix~\ref{ap:ap3} collects the complete set of parameters of the five WASP-77Ab retrievals discussed in Sect.~\ref{sect:validation}: the prior of every fitted parameter, the value adopted for every fixed one, the corresponding retrieved posteriors, and the model configuration of each run.

	\section{Overview of \texttt{GUIBRUSHR}}
        \label{sect:overview}

        \begin{figure*}
            \centering
            \includegraphics[width=0.48\textwidth, height=0.42\textheight]{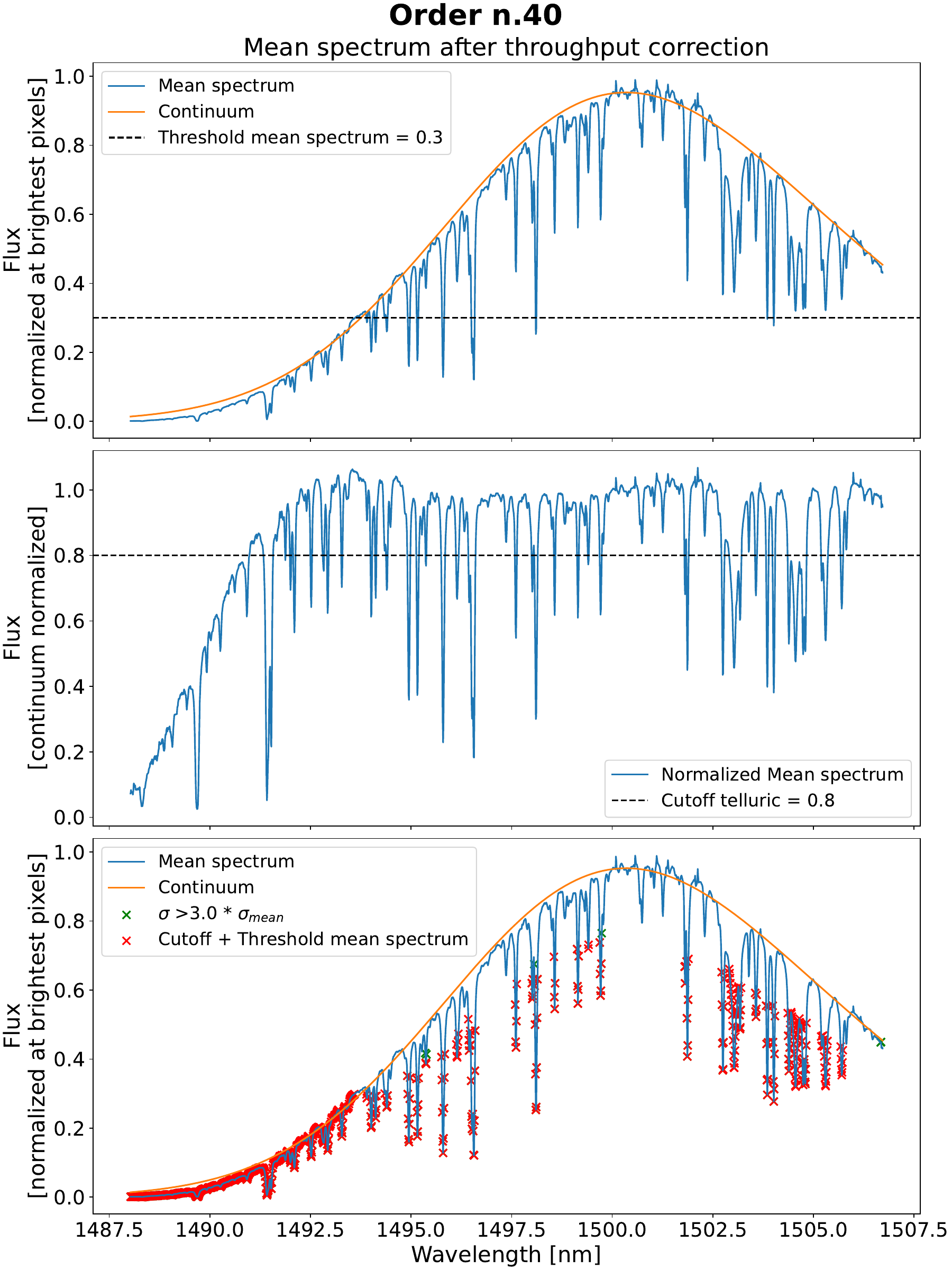}
            \hfill
            \includegraphics[width=0.48\textwidth, height=0.42\textheight]{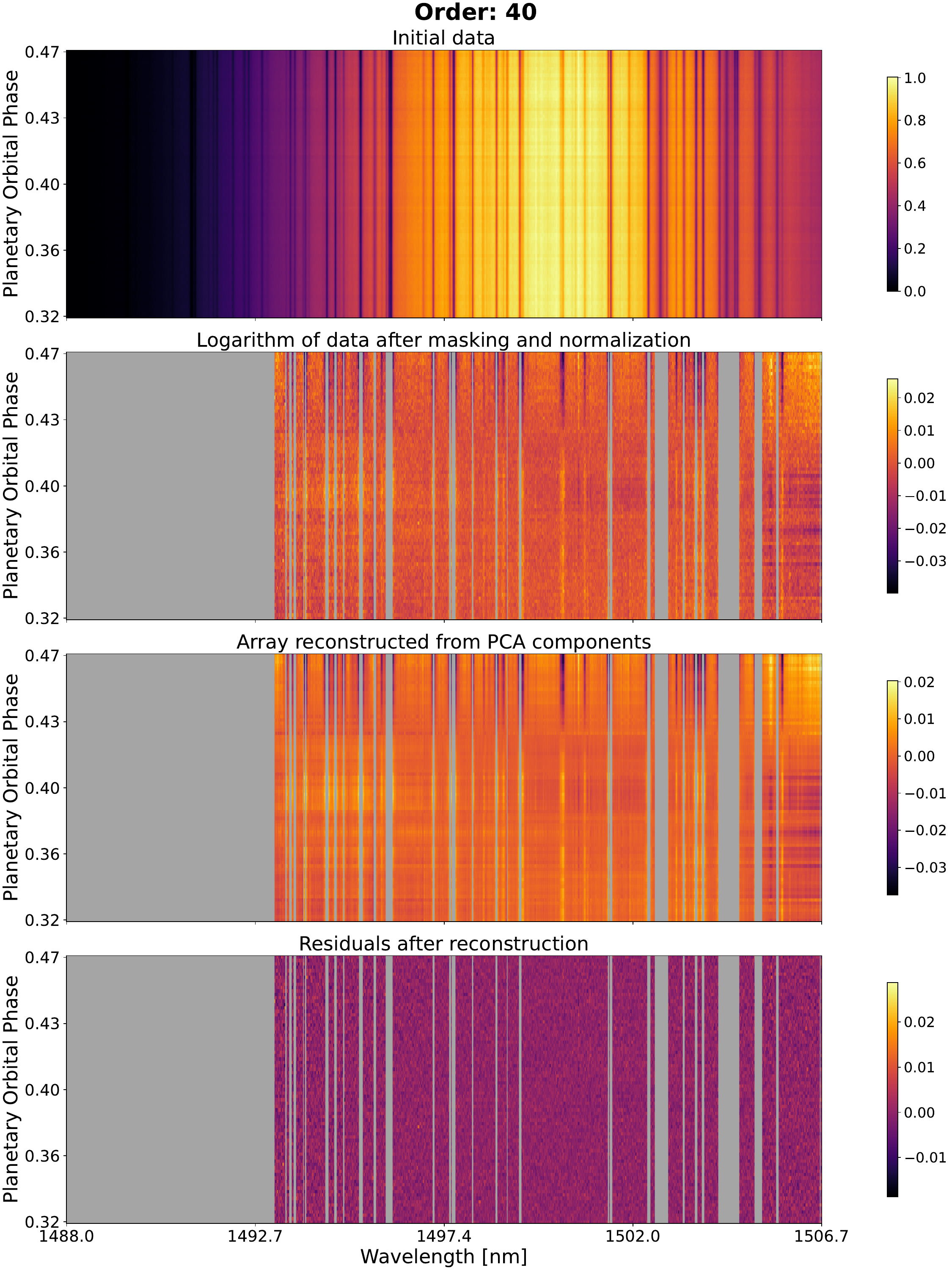}
            \caption{Telluric removal procedure for order 40 (shown here as a representative example) from IGRINS observations on 2020-12-14 of target WASP-77Ab. The same procedure is applied independently to each spectral order selected by the user for the analysis. \textit{Left:} Masking procedures. The top panel shows the mean spectrum following throughput correction with fitted continuum and threshold for line evaluation; the middle panel displays the continuum-normalized spectrum with the telluric cutoff threshold ($F_{\mathrm{cutoff}} = 0.8$, the value used in Sect.~\ref{sect:validation}); the bottom panel indicates spectral channels excluded through the masking process. \textit{Right:} Telluric correction steps. Each panel displays wavelength in nanometers along the horizontal axis and orbital phases along the vertical axis, showing the progression from initial data through masking, logarithmic transformation, normalization, and PCA reconstruction. The 760 masked spectral channels of this order (out of 1848) are shown in gray.}
            \label{fig:telluric_removal}
        \end{figure*}

    	\texttt{GUIBRUSHR} is a comprehensive tool designed to characterize the atmospheres of transiting exoplanets from transmission (transit) and emission (eclipse) spectroscopy. It supports the full analysis chain needed for this purpose: telluric and stellar removal from ground-based high-resolution spectra, cross-correlation analysis for molecular detection, forward modeling of planetary spectra at both high and low resolution, Bayesian atmospheric retrievals, and the generation of synthetic or simulated datasets for testing and validation. Analyses at high and low resolution can be performed either separately or jointly within the same retrieval framework, and datasets from multiple instruments can be combined.   
        
        \texttt{GUIBRUSHR} is a Python package with many submodules (Fig.~\ref{fig:flow}) and relies on tkinter \citep{lundh1999introduction} for the graphical implementation. The software is compatible with Python 3.10 and above. It provides a graphical interface that allows users to operate easily without having to manage multiple configuration files. At the same time, all data related to the retrieval process is stored in a local SQLite3 database, where folders, records, files, results, and internal configurations are organized so that users can easily visualize and directly interact with them through the interface, without needing to recall complex details.       
        
        The following subsections describe the expected data formats and workflows for HR and LR analyses.

    	\subsection{High-Resolution Data and Workflow}
    	\label{sect:hr_workflow}

    	    HR datasets in \texttt{GUIBRUSHR} are expected to follow a specific folder structure and naming convention. A dedicated data reduction pipeline (the \href{https://www.ict.inaf.it/gitlab/guibrushr/datareductiongianob}{Data Reduction Tool}, \citealt{amadori_drt_zenodo}), currently supporting Giano-b, HARPS-N, ESPRESSO, and CRIRES+, produces data in this format directly. However, users are free to supply reduced spectra from any instrument or reduction pipeline. The list above refers only to the Data Reduction Tool: \texttt{GUIBRUSHR} can analyze spectra from any spectrograph and in any spectral band, once they are provided in the input format described below. The IGRINS spectra used in Section~\ref{sect:validation}, for instance, are publicly available in reduced form \citep{Smith2024} and were only converted to this format.
            
            Regarding the reduction state, \texttt{GUIBRUSHR} expects spectra that have undergone standard instrumental extraction (bias subtraction, flat-fielding, order tracing, spectral alignment, and wavelength calibration). High-level corrections, specifically blaze correction, continuum normalization, and telluric/stellar removal, are performed internally by \texttt{GUIBRUSHR} (Section~\ref{sect:tell}) and should not be applied to the input files.
            
            For each observing night, data are organized in an instrument/date directory containing four mandatory inputs plus one optional quantity. These include the extracted flux array $\mathbf{F}$ of shape $(n_{\mathrm{ord}} \times n_{\phi} \times n_{\mathrm{pix}})$, with the axes in the order of the NumPy array read from the input FITS file, and the wavelength solution $\boldsymbol{\lambda}$, which can be 2D $(n_{\mathrm{ord}} \times n_{\mathrm{pix}})$ or 3D $(n_{\mathrm{ord}} \times n_{\phi} \times n_{\mathrm{pix}})$ if drift corrections are available. The third input contains the ephemeris data: the orbital phase $\phi$, the barycentric correction $v_{\mathrm{bary}}$, and the time stamps in HJD and $\mathrm{BJD}_{\mathrm{TDB}}$ (the HJD time stamps are currently not used by \texttt{GUIBRUSHR}). The fourth input is a list of valid spectral orders to exclude regions with saturated tellurics or low throughput. Optionally, order-by-order signal-to-noise ratios can be included for synthetic dataset generation. Details regarding folder structures and file naming are provided in the user guide\footnote{\url{https://www.ict.inaf.it/gitlab/guibrushr/guibrushr/-/blob/main/GUIBRUSHR_Manual.pdf}}.  
            
    	    The typical HR workflow in \texttt{GUIBRUSHR} proceeds as follows:

    	    \begin{enumerate}
    	        \item \textbf{Telluric removal}: the reduced spectra are stored in a three-dimensional data cube (spectral order $\times$ orbital phase $\times$ wavelength channel). Each order is processed with PCA (Section~\ref{sect:tell}) to remove the telluric and stellar contamination, isolating the faint planetary signal in the residuals.
    	        \item \textbf{Forward atmospheric modeling}: emission or transmission models are generated using the radiative transfer code (Section~\ref{sect:rt}) for the molecular and atomic species expected in the planetary atmosphere. These spectra serve as cross-correlation templates.
    	        \item \textbf{Cross-correlation function (CCF) analysis}: the cleaned residuals are cross-correlated against the forward models (Section~\ref{sect:ccf}) to detect the Doppler-shifted planetary signal in the radial velocity--orbital velocity ($V_{\mathrm{rest}}$--$K_p$) space.
    	        \item \textbf{Iterative optimization}: the number of PCA components per order and the selection of retained orders are refined through successive iterations \citep[][Spring and Birkby in prep.]{Basilicata2025}, in which the user inspects the CCF maps and tunes the configuration to balance telluric/stellar residual suppression against planetary signal preservation. 
    	        \item \textbf{Retrieval and results analysis}: once a satisfactory telluric removal configuration is established, the user sets up the Bayesian atmospheric retrieval, which fits a forward model based on \texttt{petitRADTRANS} \citep{Molliere2019,prt2} to the cleaned spectral residuals through the log-likelihood formulation of \citet{Brogi2019,Gibson2020}. The posterior distribution is sampled via a Differential Evolution Markov Chain Monte Carlo (DE-MCMC) algorithm \citep{Braak2006,Eastman2013}, parameterizing the planetary atmosphere through the volume mixing ratios (VMRs) of the absorbing species, the temperature--pressure (T--P) profile, the cloud-deck pressure, and the planetary orbital and rotational velocities. Convergence diagnostics, best-fit spectra, contribution plots, and posterior distributions (for either the full parameter set or user-selected subsets) can be examined through the interface (Section~\ref{sect:sampler}).
    	    \end{enumerate}
            Data from different nights and different spectrographs can be analyzed jointly. Besides increasing the signal-to-noise ratio, combining instruments can extend the wavelength coverage, and with it the set of species and the range of pressures that are probed, and can extend the coverage in orbital phase \citep[e.g.,][]{Prinoth2023, Smith2024}. A signal detected with one instrument can also be checked with the data of the others, and data at higher resolving power can be added. It also combines data with different line spread functions, noise properties, telluric residuals, and wavelength calibrations. In \texttt{GUIBRUSHR}, each night is processed with its own telluric removal and PCA reprocessing (Sections~\ref{sect:tell} and \ref{sect:pca}), and the model is convolved with the line spread function of the corresponding instrument (Section~\ref{sect:convolution}). This line spread function is a Gaussian set by the resolving power $R$ of the instrument, so the combination requires $R$ to be known and the instrumental profile to be close to a Gaussian of constant width over the spectral range. Since the spectra of each night are normalized and detrended, and the model goes through the same processing, the differences in throughput and continuum level between instruments do not require flux offset parameters. The retrieval can include a noise scaling factor $\beta_{\rm HR}$ for each night \citep[][see also Section~\ref{sect:likelihood}]{Gibson2020}, a model scale factor for each night or each instrument, and a velocity offset $\Delta V_{\rm sys}$ for each additional night of the same instrument relative to its first night.

    	\subsection{Low-Resolution Data and Workflow}
    	\label{sect:lr_workflow}

    	    LR datasets are assumed to be already extracted, meaning that the full reduction chain has been performed upstream: calibration of the raw exposures and extraction of the spectroscopic light curves, correction of the instrumental systematics, and light-curve fitting to retrieve the transit or eclipse depth in each spectral bin \citep[e.g.,][]{Tsiaras2016,Bell2022}. The user then provides the resulting broadband spectrum via a single Python dictionary containing the central wavelengths and the corresponding bin widths, together with the transit or eclipse depths and their uncertainties. The choice of leaving the LR reduction outside \texttt{GUIBRUSHR} is motivated by the fact that several robust, well-documented, and widely adopted pipelines are already available for HST and JWST data reduction \citep[e.g.,][]{Tsiaras2016,Bell2022}, making their integration into \texttt{GUIBRUSHR} unnecessary and allowing the user to rely on the community-standard tools they are most familiar with.

    	    In \textit{transmission} spectroscopy, the fundamental observable is the wavelength-dependent transit depth $\delta(\lambda) = (R_p/R_s)^2$. The stored spectrum represents the fraction of unocculted stellar flux:
    	    \begin{equation}
    	    	F_{\mathrm{obs, \, trans}}(\lambda) = 1 - \left(\frac{R_p}{R_s}\right)^2\!.
    	    	\label{eq:lr_trans}
    	    \end{equation}
    	    In \textit{emission} spectroscopy, the planetary signal is extracted by dividing the out-of-eclipse flux (when the planet's dayside is visible) by the in-eclipse flux (when only the star is visible). The stored spectrum is:
    	    \begin{equation}
    	    	F_{\mathrm{obs,\,emis}}(\lambda) 
    	    	= \frac{F_s(\lambda) + F_p(\lambda)}{F_s(\lambda)} 
    	    	= 1 + \frac{F_p(\lambda)}{F_s(\lambda)}\,,
    	    	\label{eq:lr_emis}
    	    \end{equation}
    	    where the unity term defines the normalized stellar baseline, and the received flux ratio $F_p/F_s$ (which inherently scales with the planet-to-star area ratio) is the secondary eclipse depth. It ensures the planetary contribution appears as a deviation from unity, allowing the retrieval framework to fit the data directly against identically scaled forward models.

    	    Since the planetary signal has already been extracted from the raw observations, the LR workflow is simpler than the HR one. After importing the reduced spectra and specifying whether these correspond to transmission or emission observations, \texttt{GUIBRUSHR} proceeds with the same retrieval setup, execution, and visualization workflow described for the HR module (Section~\ref{sect:hr_workflow}), with the obvious exception of the telluric reprocessing, which does not apply to space-based LR data.

    	    \texttt{GUIBRUSHR} also supports combined HR+LR retrievals, in which datasets at both resolutions are fitted simultaneously within a single Bayesian framework. In this mode, the log-likelihood contributions from each dataset are summed, enabling tighter constraints on the atmospheric properties by exploiting the complementary information content of the two spectral regimes.

    \section{Telluric Removal}
            \label{sect:tell}
            
            Ground-based HR spectroscopy requires disentangling the planetary signal from telluric and stellar contributions. \texttt{GUIBRUSHR} currently implements a method based on principal component analysis \citep[PCA;][]{Pearson1901, Hotelling1933} as its primary telluric removal technique. This approach is widely used in the exoplanet community \citep[e.g.,][]{deKok2013, Giacobbe2021}, particularly at infrared wavelengths, although every group adopts slightly different recipes. For this reason, we detail here all the steps carried out by our pipeline.
            
            The procedure consists of two stages: a masking step that identifies and excludes heavily contaminated spectral channels, followed by the PCA decomposition itself. 
            The first step is the masking procedure (Fig.~\ref{fig:telluric_removal}, left panel). We operate on the spectral matrix of each échelle order (wavelength $\times$ orbital phase) and we proceed as follows:
            
            \begin{enumerate}
            
                \item \textbf{Throughput correction}: throughput variations arising from pointing errors, seeing conditions, and sky transparency fluctuations are first removed by dividing each observed spectrum by the median value of its own 50 brightest pixels. The resulting spectrum has flux values in the range $0 \lesssim F_{\lambda} \lesssim 1$, where 0 represents no flux (e.g., saturated channels) and 1 corresponds to the peak sensitivity.
            
                \item \textbf{First mask - low-sensitivity channels}: spectral channels where the normalized flux $F_{\lambda}$ falls below a user-defined threshold $F_{\mathrm{TH}}$ are excluded. This mask removes wavelength regions with poor instrumental sensitivity. The default value is $F_{\mathrm{TH}} = 0.3$:
                \begin{equation}
                    \mathrm{Mask}_{1,\lambda} = \begin{cases} \mathrm{True} & \text{if } F_{\lambda} \leq F_{\mathrm{TH}} \\ \mathrm{False} & \text{otherwise} \end{cases}
                \end{equation}
            
                \item \textbf{Blaze correction}: the blaze function of each spectral order is estimated on the time-averaged spectrum by dividing the order into 40 windows, taking the median of the ten highest flux values within each window, and fitting these values with a skewed Gaussian profile. Dividing each order by this fit yields a continuum-normalized dataset where $0 \lesssim F_{\lambda,\mathrm{norm}} \lesssim 1$, with 1 corresponding to the continuum level.
            
                \item \textbf{Second mask - telluric and stellar contamination}: since the planetary signal is several orders of magnitude weaker than telluric absorption features, spectral channels where the continuum-normalized flux $F_{\lambda,\mathrm{norm}}$ falls below a threshold $F_{\mathrm{cutoff}}$ are flagged as contaminated and excluded:
                \begin{equation}
                    \mathrm{Mask}_{2,\lambda} = \begin{cases} \mathrm{True} & \text{if } F_{\lambda,\mathrm{norm}} \leq F_{\mathrm{cutoff}} \\ \mathrm{False} & \text{otherwise} \end{cases}
                \end{equation}
                The default value is set to $F_{\mathrm{cutoff}} = 0.8$. In our tests, we found no significant variations in the recovered detection significances for $F_{\mathrm{cutoff}}$ within the range $[0.75, 0.85]$. We nonetheless encourage the user to carefully assess the impact of this threshold on a case-by-case basis, as its optimal value depends on the airmass range, the precipitable water vapor content, and the specific spectral setting of the observations. The goal is to identify the best trade-off between the number of retained spectral channels and the suppression of telluric residuals. We note in this context that correlated residuals are not the only concern: in the cores of saturated or nearly saturated telluric lines, the transmitted stellar flux is strongly reduced, so that the associated photon noise becomes very large. Such channels therefore contribute little or no planetary signal while substantially increasing the noise budget, and their removal is beneficial even when the detrending has successfully suppressed the correlated component.
            
                \item \textbf{Third mask - phase-dependent variability}: unlike the previous masks, which operate on individual spectra, this mask targets spectral channels whose line depth varies significantly across orbital phases, typically due to changing airmass and atmospheric water vapor throughout the night. The spectral matrix undergoes a dual normalization: each column (spectral channel across all phases) is divided by its column mean, and each row (spectrum at a given phase) is divided by its row mean. The standard deviation across phases is then computed for each channel, yielding an array $\sigma_{\mathrm{phases}}$. Channels whose standard deviation exceeds a user-defined factor $\sigma_{\mathrm{factor}}$ times the median value $\sigma_{\mathrm{med}}$ of the channels retained by the first two masks are flagged:
                \begin{equation}
                    \mathrm{Mask}_{3,\lambda} = \begin{cases} \mathrm{True} & \text{if } \sigma_{\mathrm{phases}} \geq \sigma_{\mathrm{factor}} \cdot \sigma_{\mathrm{med}} \\ \mathrm{False} & \text{otherwise} \end{cases}
                \end{equation}
                The default value is $\sigma_{\mathrm{factor}} = 3$.
            
                \item \textbf{Combined mask}: The final set of excluded spectral channels is obtained with a logical OR between the three masks.
            
            \end{enumerate}
            
            Following the masking procedure, only the unmasked spectral channels of each order are retained. The subsequent PCA decomposition operates on the original (unprocessed) matrix restricted to these channels.%
            
            The PCA procedure follows closely the approach of \cite{Giacobbe2021}, and we only recap the relevant steps and differences. Firstly, the base-10 logarithm of the matrix is computed, since the airmass dependence of telluric absorption follows an exponential trend throughout the night and is more easily handled in logarithmic form. Two normalization steps can then be applied. The first, always performed, corrects for flux variations along each spectral channel by subtracting its mean across all phases. The second, optional in \texttt{GUIBRUSHR}, subtracts the mean spectrum from each phase, effectively removing most stellar spectral features.
            
        PCA decomposes the normalized matrix into orthogonal components ranked by decreasing variance. The highest-variance components are dominated by telluric and stellar contributions, which vary most significantly throughout the night, while the planetary signal remains comparatively stationary. By reconstructing the matrix using only the first $N_{\mathrm{PCA}}$ components and subtracting\footnote{We note that subtracting in logarithmic space is equivalent to a division in linear space.} it from the original (Fig.~\ref{fig:telluric_removal}, right panel), the telluric and stellar contamination is removed while the planetary signal is preserved. The number of components $N_{\mathrm{PCA}}$ is a critical user-defined parameter: too few components leave telluric residuals, while too many risk partially removing the planetary signal itself. \texttt{GUIBRUSHR} supports both a fixed number of components across all orders and an automated algorithm that determines the optimal $N_{\mathrm{PCA}}$ for each order individually using a tangent method. For each candidate number of components $n$, the algorithm reconstructs the spectral matrix using only the first $n$ components and computes the standard deviation $\sigma_n$ of the residuals. As $n$ increases, $\sigma_n$ decreases because more variance is captured by the reconstruction; however, beyond a certain point, the rate of improvement flattens. To identify this transition, the algorithm computes a normalized first derivative of the $\sigma_n$ curve, $\Delta_n = -(\sigma_{n+1} - \sigma_n)/\sigma_n$, followed by a second derivative $\Delta''_n = (\Delta_{n+1} - \Delta_n)/\Delta_n$. The second derivative is large and negative where the variance reduction is accelerating, and approaches zero where it plateaus. The optimal $n$ is taken as the first value at which $\Delta''_n$ exceeds a user-defined threshold $-\tau_{\mathrm{tangent}}$, indicating that the marginal benefit of adding further components has become negligible. If no such value is found, or if the result falls below a user-defined minimum, a fallback number of components is adopted instead. As is always the case in telluric removal from HR data, visual confirmation of successful detrending is ultimately left to the user, as the optimal number of components depends on the nature of the observations (emission vs.\ transmission), as well as on the planetary radial velocity semi-amplitude ($K_p$) and the systemic plus barycentric velocity of each exposure, which together determine the Doppler trail of the planetary signal across the detector. The reconstructed PCA matrix is then stored as a FITS file for subsequent use in the likelihood computation during the retrieval (see Section~\ref{sect:sampler}).
    	
    \section{Forward Modeling}
        \label{sect:rt}

        The forward modeling in \texttt{GUIBRUSHR} relies on solving the radiative transfer equation through external radiative transfer codes. The current primary code is \texttt{petitRADTRANS}~v3.0 \citep{Molliere2019,prt2}, which computes synthetic emission and transmission spectra on a layered atmospheric model. The validation presented in this work (Section~\ref{sect:validation}) focuses on the emission spectroscopy mode. For a detailed explanation of \texttt{petitRADTRANS}, we point the reader to \cite{Molliere2019}. Here, we only focus on the tunable parameters and aspects specific to our own implementation.

        In both transmission and emission spectroscopy modes, the atmosphere is discretized into a user-defined number of layers equally spaced in $\log_{10} P$. The number of layers and the pressure boundaries are customizable in \texttt{GUIBRUSHR}, and the default configuration uses 100~layers spanning from $\log_{10} P = -9$ to $2$~bar. The following subsections describe the opacity treatment, available databases, stellar reference spectra, and the atmospheric structure parameterizations.

        \subsection{Opacity Databases and Treatment}
            \label{sect:opacity_treatment}

            The computation of the model spectrum on the atmospheric grid requires molecular opacities, which in \texttt{GUIBRUSHR} are handled through opacity tables pre-computed from line lists and can be treated in two ways. HR analyses use the line-by-line mode exclusively (where ``line-by-line'' refers to the HR sampling format adopted in the \texttt{petitRADTRANS} terminology) while LR analyses support both line-by-line and correlated-$k$ opacities:

            \begin{itemize}
                \item \textbf{Line-by-line}: the model spectrum is computed at the full native resolution of the opacity database. In \texttt{petitRADTRANS}, high-resolution opacities are natively provided at $R = 10^6$. To reduce the computational cost while preserving sufficient spectral resolution for the instrument under consideration, \texttt{GUIBRUSHR} allows the user to define a line-by-line sampling factor that downsamples the native opacity grid by selecting every $n$-th wavelength point. For example, a sampling factor of~4 yields an effective resolution of $R \sim 2.5 \times 10^5$, which is adequate for instruments with $R \lesssim 100\,000$ such as IGRINS or CRIRES+. We stress that this operation is an approximation: the opacity grid is sub-sampled rather than properly binned, so the retained points are not guaranteed to be representative of the local line opacity, and individual line cores or weak transitions may be missed. Its sole purpose is to reduce the computational cost of the forward model, which is otherwise prohibitive when hundreds of thousands of models must be evaluated within a retrieval. The approximation is safe as long as the sampled resolution remains well above the instrumental one, since the subsequent convolution to the instrumental profile and the interpolation onto the observed wavelength grid average over many opacity points. When the line-by-line mode is used for LR datasets, the model is first computed at the full high-resolution grid. Then, for each observed wavelength point, a rectangular (tophat) bandpass is defined with a width corresponding to the instrument's spectral channel. The binned model value is computed as a weighted average of all high-resolution samples falling within that bandpass, with weights accounting for fractional overlap at the bin edges. This procedure is performed using the \textit{bin\_spectrum} function from \texttt{PyratBay} \citep{Cubillos2021}. This approach preserves the full spectral information of the high-resolution calculation, at the expense of higher computational cost.

                \item \textbf{Correlated-k} \citep{Goody1989, Lacis1991}: this method addresses the computational challenge of integrating over the rapidly varying molecular opacities within each spectral bin. Rather than sampling every individual line, the opacity values within each bin are reordered by magnitude into a smooth, monotonically increasing cumulative distribution function (the $k$-distribution). Because this function varies slowly, the integration over wavelength can be replaced by an efficient Gaussian quadrature over a small number of opacity points (typically 8--16 per bin), drastically reducing the number of radiative transfer evaluations required. The underlying assumption is that the ranking of opacity values within each spectral bin remains correlated across different atmospheric layers (i.e., the wavelengths that are most opaque in one layer tend to also be most opaque in adjacent layers), which is generally well satisfied for molecular absorption in planetary atmospheres. In \texttt{petitRADTRANS}, correlated-k tables are typically computed at $R = 1000$, although tables at other resolutions (e.g., $R = 5000$) can be used if available.
            \end{itemize}

            Molecular and atomic opacities are sourced from the databases supported by \texttt{petitRADTRANS}, which include line lists from HITEMP \citep{Rothman2010} and ExoMol \citep[e.g.,][]{Polyansky2018, Yurchenko2020, Hargreaves2020, Coles2019, Harris2006, Azzam2016}; the complete list of available opacities can be found at \href{https://petitradtrans.readthedocs.io/en/latest/content/available_opacities.html}{this link}. Both high-resolution ($R = 10^6$) and low-resolution (correlated-k) opacity files must be downloaded separately for each species of interest, at both resolutions if the user intends to perform both HR and LR analyses. A complete list of available species and their corresponding line lists is maintained in the \href{https://petitradtrans.readthedocs.io/en/latest/content/available_opacities.html}{\texttt{petitRADTRANS} documentation}. To include additional species not yet present in the local installation (e.g., newly published line lists or custom cross-sections), users should follow the \href{https://petitradtrans.readthedocs.io/en/latest/content/adding_opacities.html}{dedicated instructions}. Since \texttt{GUIBRUSHR} reads opacities directly from the \texttt{petitRADTRANS} input data directory, any species added there becomes immediately available for forward modeling and retrievals without requiring modifications to the \texttt{GUIBRUSHR} code itself. Users can also supply custom opacity tables at different resolutions, provided they follow the \texttt{petitRADTRANS} formatting specifications \citep{prt2}.

            In addition to gas-phase opacities, \texttt{GUIBRUSHR} supports the modeling of clouds and aerosols, which can significantly affect the observed spectra by introducing additional opacity sources that modify both the continuum level and the shape of molecular features. The available models are inherited from the \texttt{petitRADTRANS} cloud module \citep[][see also the dedicated \href{https://petitradtrans.readthedocs.io/en/latest/content/notebooks/including_clouds.html}{documentation page}]{Molliere2019,prt2} and include a gray cloud deck parameterized by a single cloud-top pressure $\log_{10} P_c$; a power-law scattering opacity $\kappa(\lambda) = \kappa_0 (\lambda/\lambda_0)^\gamma$ with reference wavelength $\lambda_0 = 0.35~\mu$m; a scaled Rayleigh scattering opacity controlled by a haze enhancement factor; physically grounded condensate clouds based on pre-computed Mie scattering cross-sections, parameterized by the sedimentation efficiency $f_{\mathrm{sed}}$ \citep{Ackerman2001}, the eddy diffusion coefficient $K_{zz}$, and the standard deviation of the log-normal particle size distribution $\sigma_g$; and a cloud fraction parameter $c_f$ that linearly combines a fully cloudy and a clear atmosphere following $F = c_f \, F_{\mathrm{cloudy}} + (1 - c_f) \, F_{\mathrm{clear}}$. In addition to these built-in options, \texttt{GUIBRUSHR} implements the analytical condensate opacity of \citet{Welbanks2024}, which describes the opacity of unknown condensate species (such as those absorbing in the MIRI long-wavelength range) as a skewed Gaussian-like feature in wavelength space:
            \begin{equation}
                \kappa_{\mathrm{cond}}(\lambda) = 2\,\kappa_{\mathrm{opac}}\;\varphi\!\left(\frac{\lambda - \lambda_0}{\omega}\right)\;\Phi\!\left(\xi\,\frac{\lambda - \lambda_0}{\omega}\right),
            \end{equation}
            where $\varphi$ and $\Phi$ are the standard normal PDF and CDF, $\kappa_{\mathrm{opac}}$ is the reference opacity, $\lambda_0$ the central wavelength, $\omega$ the width, and $\xi$ the skewness parameter.

        \subsection{Stellar Reference Spectra}
            \label{sect:stellar_spectra}

            In thermal emission spectroscopy, the fundamental observed quantity is the planet-to-star flux ratio $F_\mathrm{p}/F_\star$, meaning that the stellar spectrum enters the retrieval directly as a divisor of the planetary signal. The choice of stellar reference therefore has direct consequences on the retrieved planetary spectrum, in both regimes. At HR, the stellar photosphere presents its own atomic and molecular absorption features that can overlap with planetary lines, introducing systematic biases if the stellar spectrum is not modeled accurately; in addition, the stellar model sets the continuum against which the planetary signal is normalized, so that any error propagates into the line-to-continuum ratios and hence into the retrieved abundances. Similar biases also arise at LR, where the stellar continuum sets the absolute level of the planet-to-star contrast and hence governs the inferred temperature structure and chemical abundances. \texttt{GUIBRUSHR} implements all the most common approaches to stellar normalization: 

            \begin{enumerate}
                \item \textbf{Planck function}: a blackbody spectrum computed at the stellar effective temperature. This is the simplest and computationally cheapest option. \textit{Available for both HR and LR}.

                \item \textbf{Phoenix HR}: a HR synthetic stellar atmosphere model from the PHOENIX library \citep{Husser2013}. The spectrum is first broadened for stellar rotation, using the classical limb-darkened rotation profile of \citet[][ch.~18]{Gray2005} built from the target $v \sin i$; the convolution is performed on an internal grid uniform in $\ln \lambda$, since the kernel is defined in velocity space, and the result is resampled back onto the native wavelength grid. For HR analyses, this spectrum is then convolved with the instrumental Line Spread Function (LSF, see section \ref{sect:convolution}) and evaluated via spline interpolation onto the wavelength grid of each spectral order at every orbital phase, ensuring that the stellar continuum is treated at the same spectral resolution as the planetary model across the entire dataset. In the HR likelihood, the stellar spectrum of each exposure is evaluated at wavelengths Doppler-shifted by the stellar radial velocity, which combines the stellar reflex motion $K_s \sin(2\pi\phi)$, the systemic velocity, and the barycentric correction of that exposure, while the planetary model is shifted by the planetary radial velocity (Section~\ref{sect:likelihood}). For LR analyses, the high-resolution Phoenix spectrum is binned onto the LR wavelength grid using the same tophat averaging procedure applied to the planetary model. \textit{Available for both HR and LR}.

                \item \textbf{Phoenix LR}: a low-resolution Phoenix model, whose flux is converted from $F_\nu$ to $F_\lambda$ and then binned onto the LR grid with the same procedure. \textit{Available for LR only}.
            \end{enumerate}

        \subsection{Pressure--Temperature Profiles}
            \label{sect:pt}
            Currently, \texttt{GUIBRUSHR} implements five $P$--$T$ profile parameterizations, selectable through the interface:
             
            \begin{itemize}
             
                \item \textbf{Isothermal}: the simplest parameterization, with a single free parameter $T_0$ that sets a constant temperature at all atmospheric layers. This profile is useful for quick exploratory retrievals or for cases where the data do not contain sufficient information to constrain the vertical thermal structure, mainly in transmission. In emission, an isothermal atmosphere radiates as a blackbody and produces no spectral features, so this option should not be used for emission observations.
             
                \item \textbf{Madhusudhan} \citep{Madhusudhan2009}: a piecewise-analytic profile defined by six free parameters: the pressure levels at the layer boundaries $\log_{10} P_1$, $\log_{10} P_2$, $\log_{10} P_3$ (in bar), the slope parameters $\alpha_1$ and $\alpha_2$ of the upper and middle layers, and the top-of-atmosphere temperature $T_0$ (in K). We refer the reader to \citet{Madhusudhan2009} for the full analytic expression.

                \item \textbf{Guillot} \citep{Guillot2010,Line2013}: an analytic profile based on the two-stream radiative equilibrium solution, defined by four free parameters: the infrared mean opacity $\kappa_{\mathrm{IR}}$ (in $\mathrm{cm^2\,g^{-1}}$), the ratio between the optical and infrared opacity $\gamma$, the planetary internal temperature $T_{\mathrm{int}}$ (in K), and the planetary equilibrium temperature $T_{\mathrm{eq}}$ (in K). We refer the reader to \citet{Guillot2010} for the full analytic derivation.
             
                \item \textbf{Double Isothermal}: a profile defined by two anchor points in $P$--$T$ space, each specified by a pressure and a temperature ($\log_{10} P_{\mathrm{bot}}$, $T_{\mathrm{bot}}$, $\log_{10} P_{\mathrm{top}}$, $T_{\mathrm{top}}$), where ``bot'' denotes the deeper, higher-pressure anchor and ``top'' the upper, lower-pressure one.
                Above the upper anchor point and below the lower anchor point, the temperature is held constant (isothermal). Between the two anchor points, the temperature varies linearly with $\log_{10} P$, connecting the two isothermal regions. This parameterization provides a simple representation of atmospheres with a transition region between two distinct thermal regimes, using four free parameters.
             
                \item \textbf{Four-Node Spline} \citep{Smith2024}: currently the most flexible parameterization, employing four control nodes in $P$--$T$ space. Two boundary nodes are placed at the top and bottom of the atmospheric pressure grid ($\log_{10} P_0$ and $\log_{10} P_3$, fixed to the grid boundaries), with free temperatures $T_0$ and $T_3$. Two intermediate nodes ($\log_{10} P_1$, $T_1$) and ($\log_{10} P_2$, $T_2$) are fully free in both pressure and temperature, subject to the ordering constraint $\log_{10} P_0 > \log_{10} P_1 > \log_{10} P_2 > \log_{10} P_3$. A continuous profile is constructed through B\'{e}zier curve interpolation onto the atmospheric pressure grid. The profile is defined by six free parameters (four temperatures and two pressures) and can represent both monotonic and non-monotonic (i.e., thermally inverted) structures, offering a balanced trade-off between flexibility and degrees of freedom.
             
            \end{itemize}
            
        \subsection{Available Chemistry}
            \label{sect:chemistry}
            
            The chemical composition of the atmosphere determines the molecular opacities that shape the observed spectrum. \texttt{GUIBRUSHR} supports free chemistry and equilibrium chemistry, the latter with two parameterizations of the elemental abundances, each suited to different scientific objectives and data quality:
            
            \begin{itemize}
            
                \item \textbf{Free chemistry}: the volume mixing ratio (VMR) of each molecular species is treated as an independent free parameter, with no assumption of chemical consistency between species. This is the most agnostic approach: each molecule is fitted with its own $\log_{10}(\mathrm{VMR})$, assumed to be vertically constant across the atmospheric layers, allowing the retrieval to explore the full range of possible compositions without imposing thermochemical constraints. The derived VMRs can then be used to compute quantities such as the C/O ratio and atmospheric metallicity a posteriori. \texttt{GUIBRUSHR} calls the radiative-transfer module of \texttt{petitRADTRANS} and builds the chemical profiles passed to it: the VMRs are converted into the mass fractions required by \texttt{petitRADTRANS} using the mean molecular weight of each layer.
                The background atmosphere is composed of H$_2$ and He, which fill the fraction $1 - \sum_i X_i$ left by the other species, in the H$_2$/He ratio given by the user-specified values. The default values are set to $X_{\mathrm{H_2}} = 0.855$ and $X_{\mathrm{He}} = 0.145$, consistent with the solar composition values commonly adopted in atmospheric retrieval studies of giant exoplanets \citep{Asplund2009,Grevesse2010}. These follow from the solar photospheric helium abundance $\log \epsilon_{\mathrm{He}} = 10.93$ on the scale $\log \epsilon_{\mathrm{H}} = 12$, which gives $n_{\mathrm{He}}/n_{\mathrm{H}} = 10^{-1.07} \simeq 0.085$ and hence $n_{\mathrm{He}}/n_{\mathrm{H_2}} \simeq 0.170$ when all hydrogen is assumed to be in molecular form. Normalizing the two species to unity then yields $X_{\mathrm{H_2}} = 1/(1 + 0.170) \simeq 0.855$ and $X_{\mathrm{He}} = 1 - X_{\mathrm{H_2}} \simeq 0.145$.

                 \item \textbf{Equilibrium chemistry}: in this mode, the molecular abundances are not fitted individually but are instead computed self-consistently from the atmospheric composition and temperature via Gibbs free-energy minimization. \texttt{GUIBRUSHR} parameterizes the atmospheric composition through the metallicity $[\mathrm{M/H}]$ and the carbon-to-oxygen ratio C/O, using the \texttt{chemcat} package \citep{Cubillos2026}. Internally, \texttt{chemcat} first scales all heavy-element abundances uniformly with respect to the solar reference values of \citet{Asplund2021}, preserving the solar elemental ratios. The desired C/O is then imposed by adjusting only the carbon abundance, $X_{\mathrm{C}} = (\mathrm{C/O})\, X_{\mathrm{O}}$, while the oxygen abundance is held at the value set by the metallicity. Given these bulk parameters, the equilibrium volume mixing ratios of all included species are computed at each atmospheric layer as a function of the local temperature and pressure, derived from the user-chosen T--P profile.

                \item \textbf{Equilibrium chemistry with elemental abundances} (labeled ``Hybrid'' in the graphical interface): the equilibrium mode above with a different parameterization of the elemental budget. Instead of a single global metallicity and C/O, the user fits the abundances of individual elements (e.g., $[\mathrm{O/H}]$, $[\mathrm{C/H}]$, $[\mathrm{N/H}]$), which set the total budget of each element and are then distributed among all relevant molecular carriers by the equilibrium calculation.

            \end{itemize}

        \section{Cross-Correlation Analysis}
            \label{sect:ccf}
            
            In \texttt{GUIBRUSHR}, the CCF is computed between the telluric-corrected spectral matrix (Section~\ref{sect:tell}) and a model template generated through the forward modeling module (Section~\ref{sect:rt}). At each orbital phase $\phi$, the model template is Doppler-shifted over a user-defined radial velocity (RV) grid, and the correlation is evaluated at each shift. Users can select among standard Pearson correlation or weighted cross-correlation \citep[e.g.,][]{Nortmann2025}; in the latter case, the observed spectrum at each phase is divided by the variance of each spectral pixel $\sigma^2$ before being dot-multiplied with the model template. The per-pixel uncertainties $\sigma_{\lambda, o, \varphi}$ form a three-dimensional array of shape $(n_{\mathrm{ord}} \times n_{\varphi} \times n_{\mathrm{pix}})$, matching the dimensions of the spectral matrix $\mathbf{F}$, and are estimated from the data themselves, consistently with what is done in other HR analyses \citep[e.g.,][]{RiddenHarper2023}. Two components are computed independently for each spectral order: (i)~the standard deviation of each spectral pixel across all orbital phases, $\sigma^{\mathrm{phase}}_{\lambda, o}$, of shape $(n_{\mathrm{ord}} \times n_{\mathrm{pix}})$, which captures time-variable systematics such as residual telluric contamination; and (ii)~the standard deviation across wavelength channels for each individual spectrum, $\sigma^{\mathrm{spec}}_{o, \varphi}$, of shape $(n_{\mathrm{ord}} \times n_{\varphi})$, which measures the overall noise level of that particular exposure. The second component is normalized by its mean across phases, so that exposures with above-average noise receive a proportionally larger uncertainty. The full error cube is then given by the outer product:
            \begin{equation}
                \sigma_{\lambda, o, \varphi} = \sigma^{\mathrm{phase}}_{\lambda, o} \times \frac{\sigma^{\mathrm{spec}}_{o, \varphi}}{\langle \sigma^{\mathrm{spec}}_{o} \rangle_\varphi}
            \end{equation}
            This weighting scheme down-weights temporally variable channels, globally noisier exposures, and noisy phases during cross-correlation. For a given spectral order $o$:
            \begin{equation}
                \mathrm{CCF}_o(\phi, v) = \sum_\lambda \frac{d_\lambda(\phi)}{\sigma(\lambda, o, \phi)^2} \cdot m_\lambda(v)
            \end{equation}
            where $d_\lambda(\phi)$ is the observed residual spectrum and $m_\lambda(v)$ is the Doppler-shifted model template, both brought to zero mean over the pixels of the order before the product. Since the residuals are in $\log_{10}$ space, the template is also converted to $\log_{10}$ of the model flux before it is Doppler-shifted, so that data and template are compared in the same space. This is the same telluric-removed product denoted $\mathcal{R}_{i,t}$ in Section~\ref{sect:pca}. Here it is evaluated per spectral order and orbital phase in the logarithmic space produced by the PCA decomposition (Section~\ref{sect:tell}), rather than in the linear flux space used in the high-resolution likelihood (Section~\ref{sect:likelihood}).
            
            In both cases, the final CCF map is obtained by summing the per-order contributions over all spectral orders:
            \begin{equation}
                \mathrm{CCF}(\phi, v) = \sum_o \mathrm{CCF}_o(\phi, v)
            \end{equation} 
            
            The model template can optionally be convolved with the instrumental LSF (see section \ref{sect:convolution}) before cross-correlation. The convolution can be disabled for templates that are already convolved, for instance, templates computed outside \texttt{GUIBRUSHR}. It was applied to all the templates of Section~\ref{sect:ccf_validation}. Rotational broadening (Section~\ref{sect:convolution}) can be included when the template is computed in the Forward Model tab. The change of the planetary radial velocity during each exposure is currently not modeled. In this case, for the IGRINS data of Section~\ref{sect:validation}, it amounts to 0.7--1.4~km~s$^{-1}$ within the 140~s of integration of each AB frame \citep{Smith2024}, compared with an instrumental FWHM of about 6.7~km~s$^{-1}$ at $R \approx 45\,000$. Additional options include support for eccentric orbits, Doppler shadow correction for transit observations (accounting for the stellar line distortion caused by the planet occulting different portions of the rotating stellar disk), and the ability to mask specific RV or orbital phase ranges to exclude contaminated or problematic data. The Doppler shadow correction follows the methodology described by \cite{Rainer2021}. The correction is implemented by fitting a bi-Gaussian profile to the mean of the spectra, which are first shifted into the Doppler shadow reference frame according to the formulations in \cite{Cegla2016} 
            
            The result is a two-dimensional CCF map (RV $\times$ orbital phase) in which the planetary signal appears as a trail whose slope traces the planet's changing radial velocity throughout the observation. When multiple nights or instruments are available, \texttt{GUIBRUSHR} can combine their CCF maps to increase the overall signal-to-noise ratio. The combination is performed at the level of the individual exposures rather than on the per-night $(K_p, v_{\mathrm{sys}})$ maps. Specifically, the CCF time-series from all nights are concatenated along the orbital-phase axis and sorted by phase, producing a single global dataset.
             
            To quantify the detection significance, the individual CCF profiles are co-added in the planet's rest frame by shifting each phase according to a trial orbital velocity semi-amplitude $K_p$ and systemic velocity $v_{\mathrm{sys}}$, as commonly done in the literature since the inception of the methodology \citep[e.g.,][]{Brogi2012}. This is repeated over a two-dimensional grid of $K_p$ and $v_{\mathrm{sys}}$ values, producing a detection map in which the planetary signal appears as a peak near the true orbital parameters, from which it can be displaced by planetary rotation and atmospheric dynamics. The $K_p$ search range is user-defined. The detection significance is expressed as a signal-to-noise ratio (SNR), computed by dividing the peak value by the standard deviation of the map in regions far from the expected signal (at RV offsets between user-defined inner and outer boundaries, typically $25$--$75~\mathrm{km\,s^{-1}}$ from the best $v_{\mathrm{sys}}$). Since the standard deviation of the cross-correlation noise is used to transform the CCF maps into SNR maps (as common in the literature), it is important that the distribution of the CCF noise is not biased by, e.g., low-frequency variations that would inflate the noise estimate and artificially lower the SNR. To this end, a high-pass filter can optionally be applied to the CCF profiles before co-addition, subtracting a smoothed version of each profile to remove such low-frequency variations. For each trial $K_p$, after each CCF profile has been shifted to the planet rest frame, the filter subtracts from it its running mean over 40 samples of the RV grid (40~km~s$^{-1}$ for an RV step of 1~km~s$^{-1}$). Structures broader than this window are removed, and the profiles are then averaged over the exposures. The filter acts only on the CCF maps used to assess detections. The retrieval likelihood (Section~\ref{sect:likelihood}) is computed on the residual spectra and on the reprocessed model, without CCFs, so it is not affected by the filter. The filter was not applied to the CCF maps shown in Section~\ref{sect:validation}.

    	\section{Bayesian Retrieval Sampler}
            \label{sect:sampler}

            \texttt{GUIBRUSHR} implements a custom, parallelized Python version of the EXOFAST fitting algorithm \citep{Eastman2013}, based on the differential evolution Markov chain Monte Carlo (DE-MCMC) technique \citep{Braak2006}. DE-MCMC combines the global exploration capabilities of differential evolution \citep{Storn1997} with the rigorous probabilistic framework of MCMC sampling \citep{Gilks}.

            This choice of sampler offers several advantages over alternative approaches commonly adopted in atmospheric retrieval codes. In standard MCMC methods, the proposal distribution must be manually tuned or estimated from preliminary runs, and convergence can be slow when the posterior exhibits strong correlations between parameters. DE-MCMC overcomes these limitations by running multiple chains simultaneously that learn from each other's evolution: the proposal for each chain is constructed from the difference between two randomly selected chains, so the ensemble naturally captures the scale, orientation, and correlations of the parameter distribution. Diverging chains indicate that the parameter space is being broadly explored and lead to larger proposal steps, while converging chains prompt smaller steps to efficiently sample near the maximum likelihood. We adopt DE-MCMC because the present implementation focuses on posterior parameter estimation and benefits from the natural parallelization of multiple interacting chains; in this regime, DE-MCMC tends to scale reasonably well with the number of free parameters, which in atmospheric retrievals can easily exceed 10--15 when multiple molecular species, temperature nodes, cloud parameterizations, and instrumental parameters are fitted simultaneously. Nested-sampling methods \citep[e.g.,][]{Skilling2006, Feroz2009} remain a powerful alternative, particularly when Bayesian evidence estimates, or robust exploration of multimodal posteriors are required; a systematic benchmark against modern nested samplers is beyond the scope of this work.

            Users can customize both the number of chains per free parameter and the number of CPU cores allocated for the parallelization, allowing optimization based on available hardware resources. By default, \texttt{GUIBRUSHR} launches two chains per free parameter, each on a separate CPU core.

            At each MCMC step, the forward model pipeline is evaluated in a fixed sequence: (i) the atmospheric spectrum is computed via petitRADTRANS (Section~\ref{sect:rt}); (ii) for HR data the model is convolved with the instrumental and rotational profiles (see Section~\ref{sect:convolution}); (iii) for HR data, the model is processed through the same PCA filter (Section~\ref{sect:tell}) obtained by the observations (see Section~\ref{sect:pca}); (iv) the likelihood is evaluated and used to drive the DE-MCMC acceptance criterion (see Section~\ref{sect:likelihood}).

        \subsection{Spectral Convolution}
            \label{sect:convolution}

            Before the HR spectrum can be compared to observed data, it must be processed to account for instrumental broadening and the planet's rotation. These effects are applied through two sequential convolutions. For emission analyses, the resulting planetary spectrum is then combined with the convolved stellar spectrum.
            
            In the first step, the planetary spectrum is convolved with the instrumental LSF, which describes the response of the spectrograph to a monochromatic input and thus adds a further broadening on top of the physical mechanisms (natural, Doppler, and pressure broadening) that already shape the intrinsic line profiles. The LSF is approximated as a Gaussian profile with a single Full Width at Half Maximum (FWHM), which assumes that the instrumental profile is approximately constant across the full spectral range.
            The adoption of a single discrete convolutional kernel requires that the kernel and the model spectrum share the same velocity grid spacing, and that the model is computed at constant resolving power $R_\mathrm{model}$.

            When planetary rotation is included as a free parameter, the rotational kernel is first convolved with the model, and the LSF is then applied to the result.

            We model the LSF as a Gaussian fully specified by the resolving power $R$ of the instrument, with half-width at half-maximum $\mathrm{HWHM} = c/(2R)$ (e.g., for an instrument such as IGRINS $R \approx 45\,000$, $\mathrm{HWHM} \approx 3.3~\mathrm{km\,s^{-1}}$). The kernel is tabulated on a fine, uniform velocity grid spanning $\pm 30~\mathrm{km\,s^{-1}}$ with a step of $0.1~\mathrm{km\,s^{-1}}$ (601 points), a range over which the Gaussian has dropped well below numerical relevance.

            The remaining steps of the LSF convolution (such as resampling of the kernel onto the local model pixel grid, discrete convolution using the \texttt{scipy.signal.convolve} in \texttt{valid} mode, and a final unit-sum renormalization) are shared with the rotational broadening described below and are detailed in the next paragraph. 

            The model lives on a log-uniform grid of constant resolving power $R_\mathrm{model}$, with pixel velocity step $\delta v = c/R_\mathrm{model}$ (e.g.\ $\delta v \simeq 1.2~\mathrm{km\,s^{-1}}$ for $R_\mathrm{model} = 2.5\times 10^{5}$). The analytic kernel is recast onto a resampled grid of 321 odd-numbered points with spacing $\delta v$ and half-extent $160\,\delta v$ via a cubic B-spline (\texttt{scipy.interpolate.splrep}/\texttt{splev}).
            The discrete convolution between an $N$-point signal and a $K$-point kernel is then evaluated through \texttt{scipy.signal.convolve} in \texttt{valid} mode, which retains the $N-K+1$ central output points and discards the $\lfloor K/2 \rfloor = 160$ boundary pixels on each side; the wavelength array is trimmed consistently.

            The second convolution accounts for solid-body rotational broadening \citep{Boucher2023}. A planet rotating rigidly with angular frequency $\omega$ produces a disk-integrated kernel $K(v)$ that sums the flux of all surface elements sharing the same line-of-sight velocity $v = \omega\,x$, where $x$ is the projected distance from the rotation axis. The MCMC parameter \texttt{omegad} is sampled in $\log_{10}$ of $\omega$ in $\mathrm{d}^{-1}$ and converted to SI inside via $\omega\,[\mathrm{s}^{-1}] = 10^{\texttt{omegad}}/86400$. 
            
            \paragraph{Emission.}
            In emission spectroscopy, the kernel weight is the chord length $2\sqrt{R_p^2 - x^2}$ of a uniformly bright disk; substituting $x = v/\omega$ and absorbing the constant $2R_p$ into the normalization, one recovers the classical semi-elliptical profile,
            \begin{equation}
                K(v) \propto \sqrt{1 - (v/v_\mathrm{eq})^2}, \quad |v| \le v_\mathrm{eq},
                \label{eq:rot_kernel_emission}
            \end{equation}
            with equatorial velocity $v_\mathrm{eq} = \omega R_p$ and $K(v)=0$ outside. The profile peaks at $v=0$ and vanishes at the limbs, so faster rotation or a larger radius yields a broader kernel of full width $2 v_\mathrm{eq}$. The uniform-disk approximation neglects limb darkening, which would produce a slightly narrower and more peaked profile. 

            \paragraph{Transmission.}
            In transmission spectroscopy, the relevant region is the optically-thin atmospheric annulus between $R_p$ and $R_p + z$, with $z = 5\,H$ and scale height $H = k_B T_\mathrm{eq}/(\mu\, m_H\, g)$ \citep{Boucher2023}. Two characteristic velocities arise: $v_\mathrm{eq} = \omega R_p$ at the planetary limb and $v_\mathrm{eq,atm} = \omega (R_p + z)$ at the outer atmospheric edge. For $v_\mathrm{eq} \le |v| < v_\mathrm{eq,atm}$ the line of sight crosses the annulus only; for $|v| < v_\mathrm{eq}$ the central opaque disk subtracts the back portion of the chord:
            \begin{equation}
                \label{eq:rot_kernel_transmission}
                K(v) \;\propto\;
                \begin{cases}
                    \dfrac{\ell_\mathrm{out}(v) - \ell_\mathrm{in}(v)}{z}, & |v| < v_\mathrm{eq}, \\[1.0ex]
                    \dfrac{\ell_\mathrm{out}(v)}{z},                       & v_\mathrm{eq} \le |v| < v_\mathrm{eq,atm}, \\[1.0ex]
                    0,                                                      & |v| \ge v_\mathrm{eq,atm},
                \end{cases}
            \end{equation}
            with $\ell_\mathrm{out}(v) \equiv \sqrt{(R_p+z)^2 - (v/\omega)^2}$ and $\ell_\mathrm{in}(v) \equiv \sqrt{R_p^2 - (v/\omega)^2}$.
            The two branches join continuously at $|v|=v_\mathrm{eq}$. Day/night terminator asymmetries (e.g.\ from equatorial winds or thermal contrast across the morning and evening limbs) are captured by a per-night free parameter $f_\mathrm{rot}$, sampled in $\log_{10}$, that multiplies the kernel for $v>0$ before normalization.

        \subsection{PCA-Based Model Pre-processing}
            \label{sect:pca}

            The telluric removal step (Section~\ref{sect:tell}) produces two outputs per spectral order that are both used during the retrieval: (i) the \textit{residual spectra} $\mathcal{R}_{i,t}$ (the log-domain data, indexed by pixel $i$ and exposure $t \in \mathcal{T}_{\rm in}$, where $\mathcal{T}_{\rm in}$ is the set of exposures that enter the likelihood, i.e.\ the in-transit exposures for transmission and all the exposures of the sequence for emission, after subtracting the PCA reconstruction) which serve as the observations in the likelihood; and (ii) the \textit{PCA-reconstructed systematic model} $\hat{S}$, i.e.\ the telluric, stellar, and instrumental signal that was identified and removed by the PCA decomposition of the data.

            Because the same PCA filter distorts the faint planetary signal (the leading components can absorb features from planetary lines), the forward model must be passed through an identical filtering operation at each MCMC step \citep{Brogi2019, Gibson2020}. \texttt{GUIBRUSHR} implements two reprocessing modes, which differ only in whether the model is filtered through PCA or not. In the default \textit{hard} reprocessing mode, setting $m_i = \log_{10}(\mathcal{F}_i)$ for the log-domain planetary flux at pixel $i$ (e.g.\ $\mathcal{F}_i = 1-(R_p/R_\star)^2$ in transmission), the working matrix is assembled by injecting the model into the columns of $\hat{S}$ that correspond to the exposures in $\mathcal{T}_{\rm in}$ (Eq.~\ref{eq:workmat}):
            \begin{equation}
                \mathcal{M}_{ij} = \hat{S}_{ij} + m_i\,\delta_{j\in\mathcal{T}_{\rm in}},
                \label{eq:workmat}
            \end{equation}
            where $i = 1\ldots N_\lambda$ indexes spectral pixels, $j = 1\ldots N_t$ time exposures, $\mathcal{T}_{\rm in}$ denotes the set of exposures defined above, and $\delta_{j\in\mathcal{T}_{\rm in}}$ equals unity for these exposures and zero otherwise. If the per-pixel mean spectrum was subtracted during preprocessing, it is first restored to $\hat{S}$ before injection, ensuring $\mathcal{M}$ matches the pre-PCA data structure. Column-wise mean-centering is then applied:
            \begin{equation}
                \tilde{\mathcal{M}}_{ij} = \mathcal{M}_{ij} - \frac{1}{N_\lambda}\sum_{k=1}^{N_\lambda} \mathcal{M}_{kj},
                \label{eq:colcenter}
            \end{equation}
            and optionally row-wise subtraction as well 
            \begin{equation}
                \tilde{\mathcal{M}}_{ij} \leftarrow \tilde{\mathcal{M}}_{ij} - \frac{1}{N_t}\sum_{l=1}^{N_t} \tilde{\mathcal{M}}_{il}.
                \label{eq:rowcenter}
            \end{equation}
            PCA on $\tilde{\mathcal{M}}$ yields projection scores $\mathbf{P}\in\mathbb{R}^{N_\lambda\times N_{\rm PCA}}$ onto the first $N_{\rm PCA}$ principal components; augmenting with a constant term gives the design matrix $\mathbf{C} = [\mathbf{P}\;\mathbf{1}]\in\mathbb{R}^{N_\lambda\times(N_{\rm PCA}+1)}$. Decomposing $\mathbf{C} = \mathbf{U}_C\boldsymbol{\Sigma}_C\mathbf{V}_C^H$ (where $\mathbf{U}_C$, $\mathbf{V}_C$ are orthogonal matrices and $\boldsymbol{\Sigma}_C$ is the diagonal matrix of singular values), the least-squares coefficient matrix $\hat{\mathbf{X}}$ is obtained via Eq.~\ref{eq:svdreg}:
            \begin{equation}
                \hat{\mathbf{X}} = \mathbf{V}_C\boldsymbol{\Sigma}_C^{-1}\mathbf{U}_C^T\,\tilde{\mathcal{M}}.
                \label{eq:svdreg}
            \end{equation}
            Subtracting the systematic reconstruction from the mean-centered matrix yields the PCA-filtered model residuals (Eq.~\ref{eq:mres}):
            \begin{equation}
                \mathcal{M}_{\rm res} = \tilde{\mathcal{M}} - \mathbf{C}\hat{\mathbf{X}}.
                \label{eq:mres}
            \end{equation}
            These residuals encode the model after undergoing the same filtering that produced product~(i) ($\mathcal{R}_{i,t}$), and only the exposures in $\mathcal{T}_{\rm in}$ enter the likelihood. In the \textit{soft} mode, $\hat{S}\to\mathbf{0}$, so only column-mean subtraction is applied without any PCA removal. This mode is intended for validation and injection tests on data that have not been filtered with PCA, such as synthetic datasets generated without telluric and stellar contamination (Section~\ref{sect:synth_HR}). Real ground-based data, whose residuals come from the PCA filtering, require the hard mode.

        \subsection{Likelihood Functions}
            \label{sect:likelihood}

            The likelihood functions adopted for atmospheric retrieval \citep{Brogi2019, Gibson2020} differ by spectral resolution. At HR, the model must account for the telluric and stellar contamination that has been partially removed during data processing:

            \begin{equation}
            	\begin{split}
            		\chi^2_{\rm HR} &= \sum_{i=1}^{N_\lambda} \sum_{t\,\in\,\mathcal{T}_{\rm in}} \left( \frac{10^{\mathcal{R}_{i,t}} - \left[1 + \mathrm{SF}\left(10^{[\mathcal{M}_{\rm res}]_{i,t}} - 1\right)\right]}{\beta_{\rm HR}\,\sigma_{i,t}} \right)^2, \\
            		\ln \mathcal{L}_{\rm HR} &= -\frac{N_{\rm HR}}{2}\ln(2\pi) - N_{\rm HR}\ln\beta_{\rm HR} \\
            		&\quad - \sum_{i,t} \ln \sigma_{i,t} - \frac{1}{2}\,\chi^2_{\rm HR},
            	\end{split}
            \end{equation}

            \noindent where $\mathcal{R}_{i,t}$ and $[\mathcal{M}_{\rm res}]_{i,t}$ are the observed log-domain residual and the corresponding element of the PCA-filtered model matrix (Eq.~\ref{eq:mres}) at pixel $i$ and exposure $t$, both exponentiated back to linear flux space before differencing; $\mathrm{SF}$ is a free spectral scale factor, sampled in logarithmic space as $\log_{10}(\mathrm{SF})$, that multiplies the line contrast $10^{[\mathcal{M}_{\rm res}]_{i,t}}-1$ of the reprocessed model in linear flux space (the same role as $a$ in \citet{Brogi2019}, which scales the mean-subtracted model, and as $\alpha$ in \citet{Gibson2020}, which multiplies the processed model in the likelihood); $\sigma_{i,t}$ is the per-pixel data uncertainty in linear space, the same quantity introduced in Section~\ref{sect:ccf} as $\sigma(\lambda, o, \phi)$, with $i,t$ corresponding respectively to the wavelength/order pair $(\lambda, o)$ and the orbital phase $\phi$ of that section; $\beta_{\rm HR}$ is a free per-night parameter that rescales $\sigma_{i,t}$ to absorb underestimated or correlated formal errors; and $N_{\rm HR}$ is the number of unmasked pixel-exposure pairs entering the sum for that night. At LR, the likelihood compares the observed emission/transmission depths directly with the binned model:

            \begin{equation}
            	\begin{split}
            		\chi^2_{LR} &= \sum \left( \frac{S_{\text{obs}_{LR}} - S_{\text{binned}}}{\beta_{LR}\,\sigma_{\text{total}_{LR}}} \right)^2 \\
            		\log \mathcal{L}_{LR} &= -\frac{N_{LR}}{2}\log(2\pi) - N_{LR}\log\beta_{LR} \\
            		&\quad - \sum \log(\sigma_{\text{total}_{LR}}) - \frac{1}{2} \chi^2_{LR}
            	\end{split}
            \end{equation}

            \noindent where $S_{\text{obs}_{LR}}$ is the observed spectrum at LR, $S_{\text{binned}}$ is the model binned at the instrument bandwidth for each wavelength point, $\sigma_{\text{total}_{LR}}$ is the per-point uncertainty, selected as the upper or lower formal error according to the sign of the residual, $\beta_{LR}$ is a free parameter per LR instrument that rescales $\sigma_{\text{total}_{LR}}$, and $N_{LR}$ is the number of wavelength points for that instrument. For combined HR+LR retrievals, the total log-likelihood is simply the sum of the two contributions:
            
            \begin{equation}
            	\log \mathcal{L}_{TOT} = \log \mathcal{L}_{HR} + \log \mathcal{L}_{LR}
                \label{eq:final}
            \end{equation}
            
            \noindent which assumes that the HR and LR datasets are statistically independent, as expected when they are obtained with different instruments at different epochs.

        \begin{figure*}
            \centering
            \hfill
            \begin{minipage}[t]{0.32\textwidth}
                \centering
                \includegraphics[width=\textwidth]{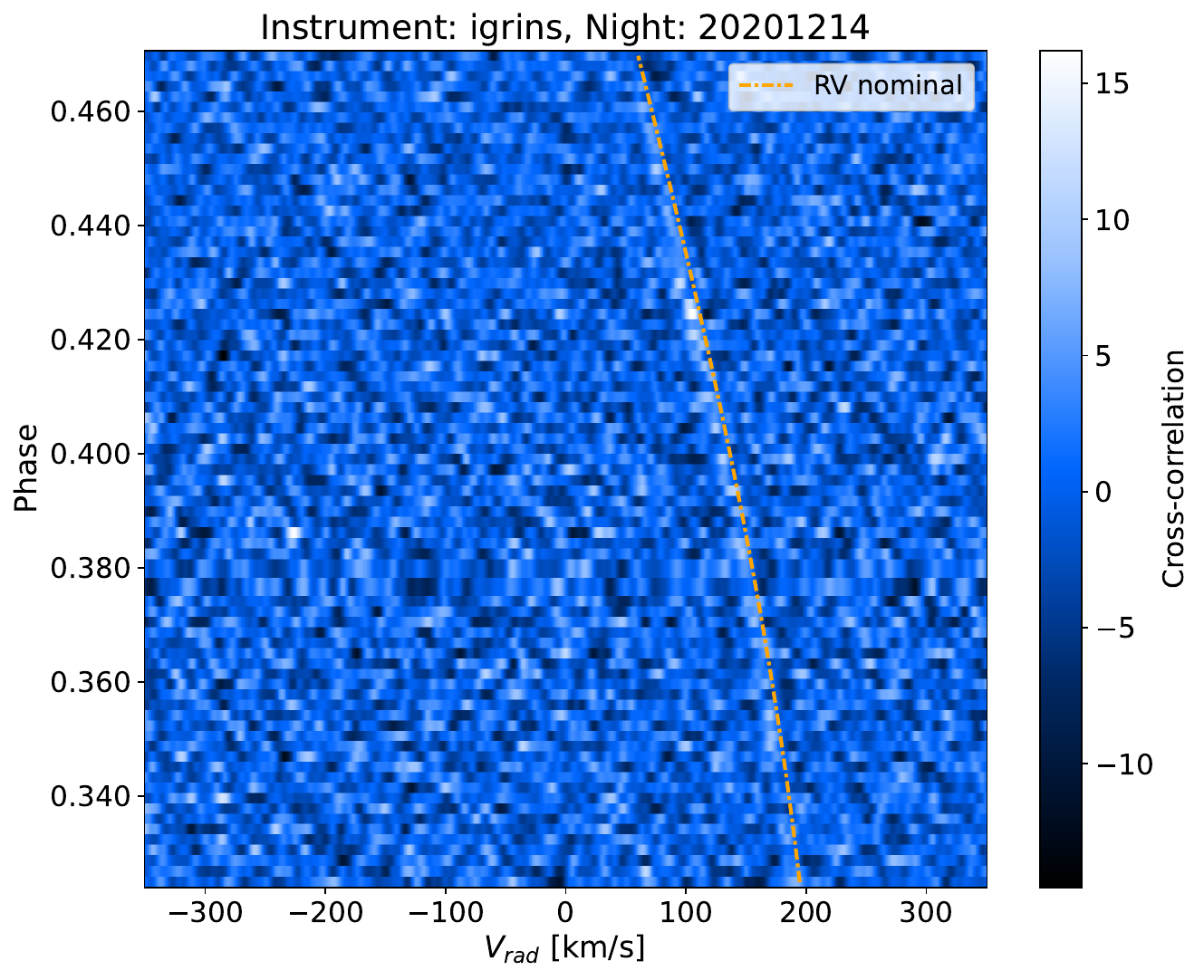}\\[2pt]
                \includegraphics[width=\textwidth]{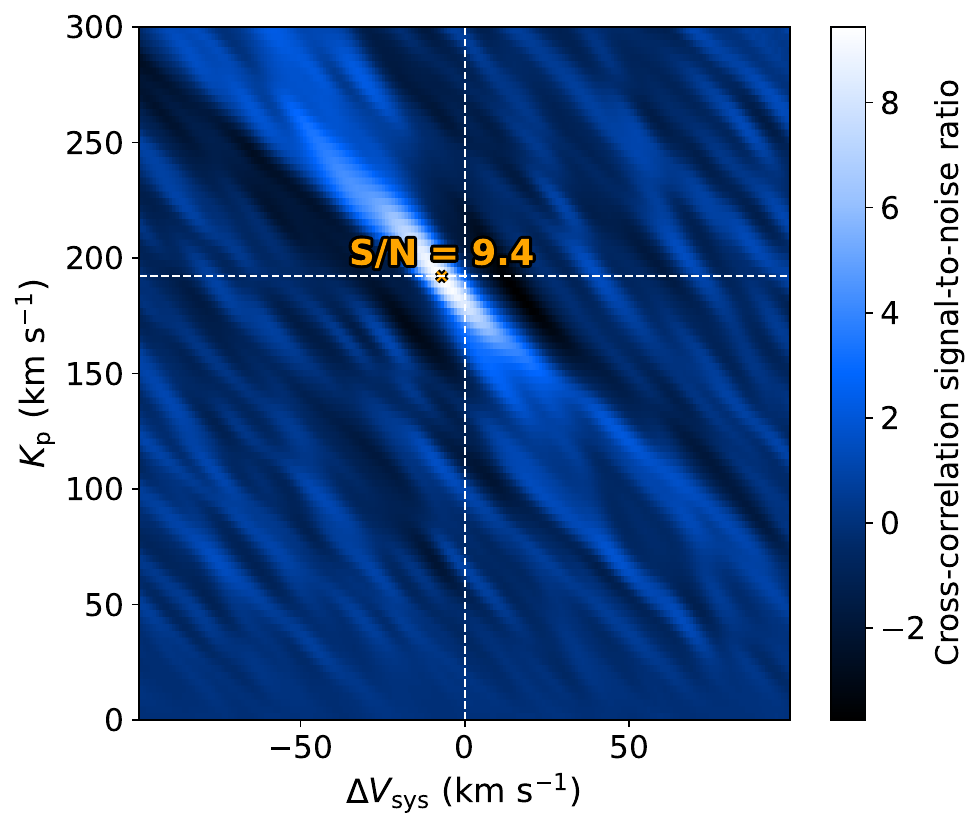}
            \end{minipage}%
            \hfill
            \begin{minipage}[t]{0.32\textwidth}
                \centering
                \includegraphics[width=\textwidth]{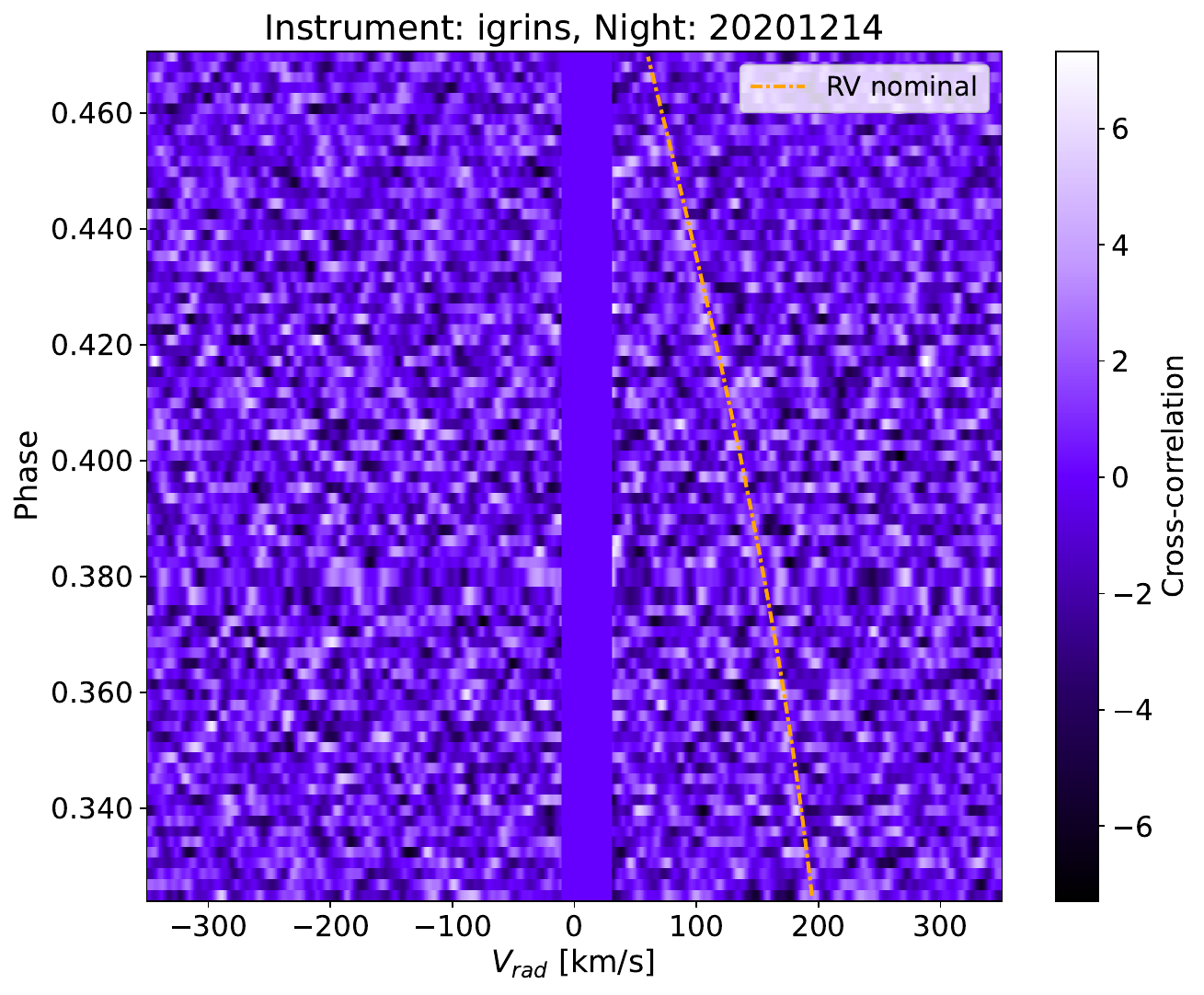}\\[2pt]
                \includegraphics[width=\textwidth]{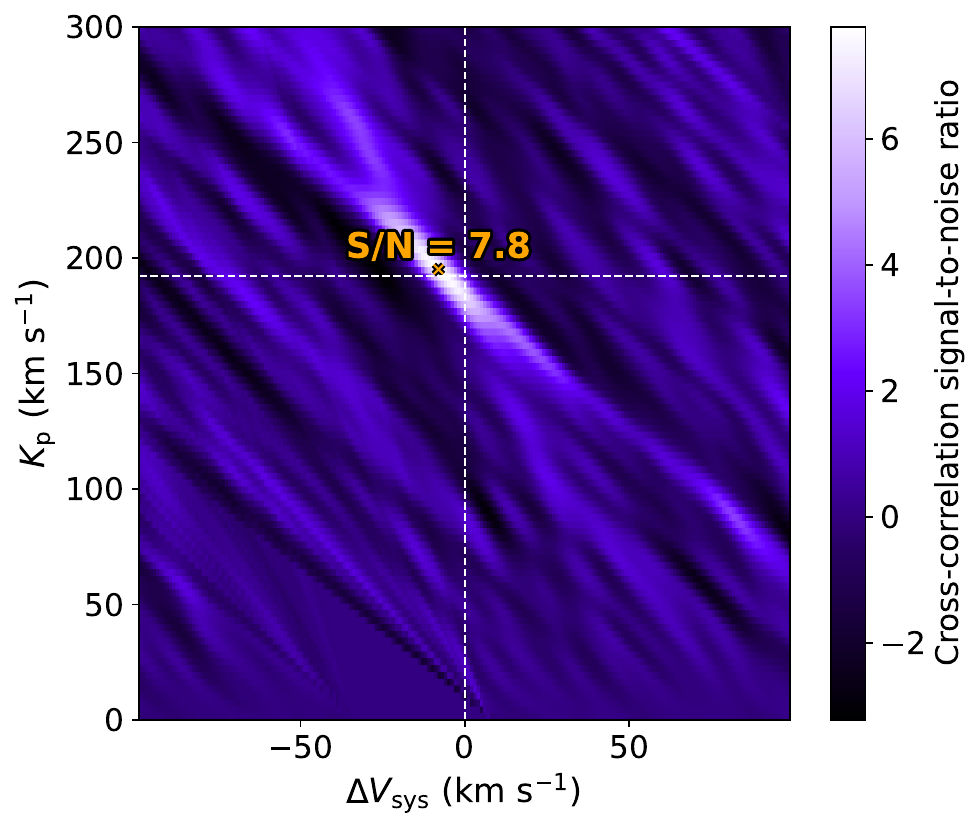}
            \end{minipage}
            \begin{minipage}[t]{0.32\textwidth}
                \centering
                \includegraphics[width=\textwidth]{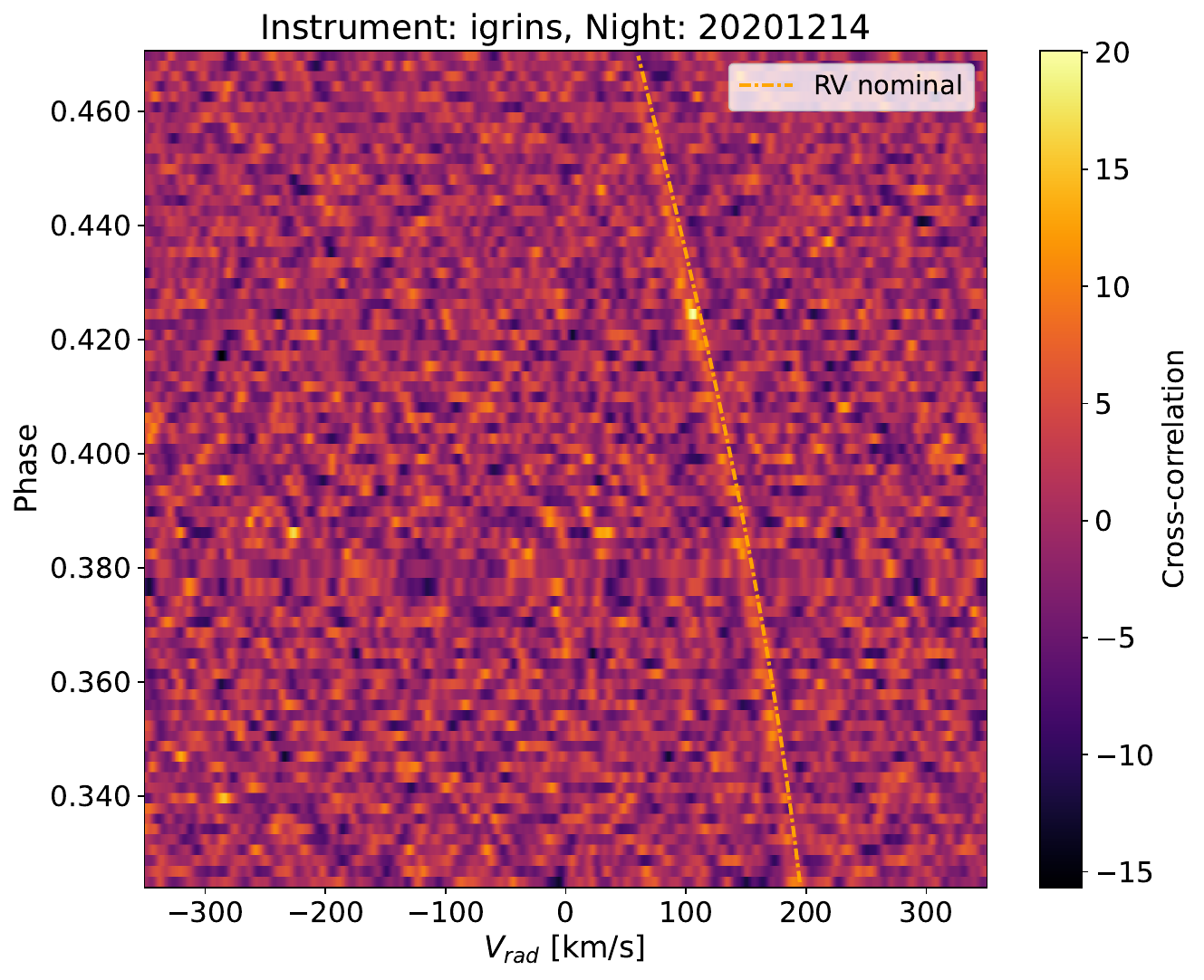}\\[2pt]
                \includegraphics[width=\textwidth]{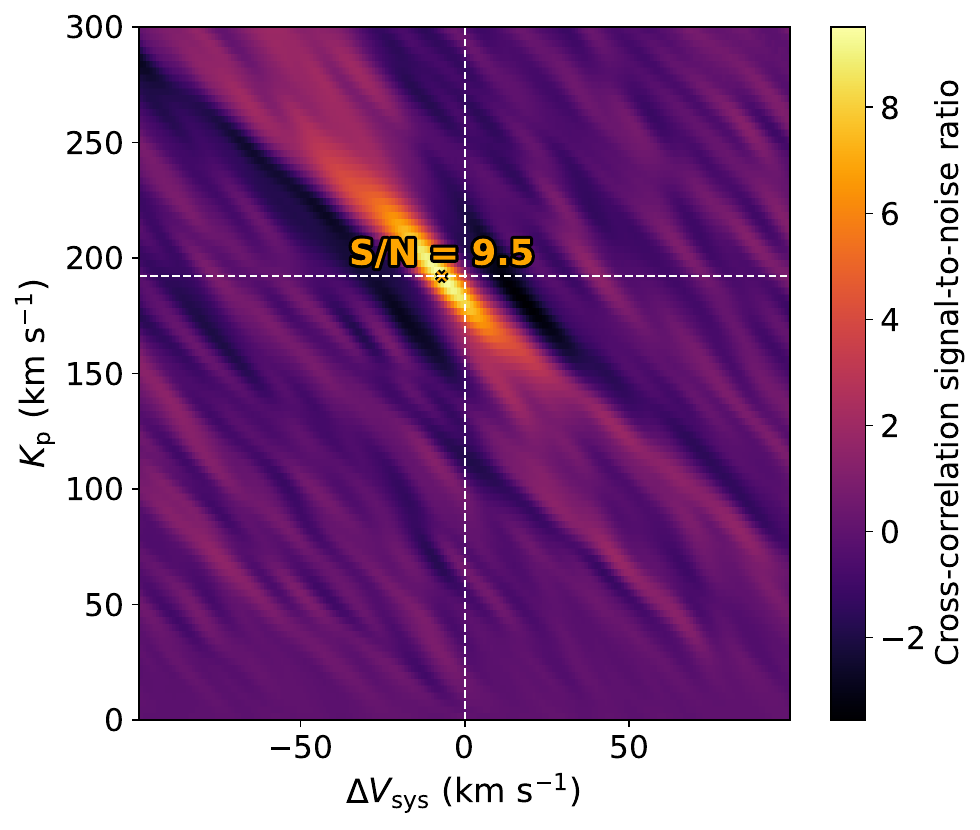}
            \end{minipage}%
            \caption{Trail maps (top panels) and $V_{rest}-K_p$ maps. \textit{Left}: Model~1 including only H$_2$O (VMR $= 9.529 \times 10^{-5}$). \textit{Center}: Model~2 including only CO (VMR $= 1.530 \times 10^{-4}$). \textit{Right}: Model~3 including both species at their respective abundances.}
            \label{fig:CCF}
        \end{figure*}

    \section{Generation of HR Datasets} 
        \label{sect:synth_HR}
        \texttt{GUIBRUSHR} provides two modes to simulate artificial HR observations for testing and validating the analysis pipeline. In \textit{synthetic} mode, the full spectroscopic observation is built from physical models of each component. In \textit{simulation} mode, the orbital phases of real observed spectra are shuffled to remove temporal correlations between adjacent exposures while preserving their individual noise properties, providing a quick, data-driven alternative.

        In synthetic mode, the planetary signal is a forward model generated within \texttt{GUIBRUSHR} (Section~\ref{sect:rt}). The whole atmosphere is modeled and parameterized by \texttt{GUIBRUSHR} (e.g., the T--P profile, free or equilibrium chemistry, and clouds, Sections~\ref{sect:pt}, \ref{sect:chemistry}, and \ref{sect:opacity_treatment}), and \texttt{petitRADTRANS} computes the radiative transfer through it. The model is Doppler-shifted at each orbital phase according to the planet's radial velocity. The stellar spectrum is obtained from the PHOENIX archive \citep{Husser2013}: the user provides the stellar effective temperature, surface gravity, and metallicity, and \texttt{GUIBRUSHR} downloads the corresponding model, convolves it with the instrumental LSF, and normalizes it by its fitted continuum. The telluric absorption spectrum can be generated in two ways: either by querying the ESO SkyCalc tool at each orbital phase with the appropriate airmass (computed from the target coordinates and observation time) and precipitable water vapor (PWV), or by interpolating a precomputed grid of telluric transmission spectra in $\log$-space as a function of PWV and scaling by the airmass via Beer-Lambert's law. In the latter mode, a realistic PWV time series is generated using an autoregressive AR(1) process with an exponential transformation to ensure positive values, producing temporally correlated variations that mimic real atmospheric conditions. The final synthetic spectrum at each phase is assembled as:
        \begin{equation}
            S_\mathrm{syn} = T_\lambda \cdot F_\mathrm{cont} \cdot S_{\star,\mathrm{norm}} \cdot S_\mathrm{planet} + \epsilon
        \end{equation}
        where $T_\lambda$ is the telluric transmission, $F_\mathrm{cont}$ is the continuum flux level, $S_{\star,\mathrm{norm}}$ is the continuum-normalized stellar spectrum, $S_\mathrm{planet}$ is the planetary model (set to unity outside transit for transmission spectroscopy), and $\epsilon$ is photon noise computed as $\epsilon = \sqrt{S_\mathrm{syn,\,noiseless}} \times f_\mathrm{noise} \times \mathcal{N}(0,1)$, where $f_\mathrm{noise}$ is a user-defined scaling factor. Alternatively, noise can be derived from existing reduced observations when their data structure is compatible with the \texttt{GUIBRUSHR} input format. $F_\mathrm{cont}$ is obtained by fitting a second-degree polynomial to continuum points of each order and exposure of a real observed sequence, so it already contains the stellar continuum, the blaze function, and the throughput variations of those observations. The PHOENIX spectrum is therefore divided by its own fitted continuum, so that only its line structure enters $S_{\star,\mathrm{norm}}$ and the stellar continuum is not counted twice. The planet-to-star contrast is unaffected by this normalization: in emission, $S_\mathrm{planet} = 1 + (F_p/F_\star)(R_p/R_\star)^2$ is computed by the forward model with the absolute stellar flux (Section~\ref{sect:stellar_spectra}).

	\section{Validation}
        \label{sect:validation}

    	WASP-77Ab is a tidally locked transiting hot Jupiter orbiting a G8V star \citep{Maxted2013}. The planet has an equilibrium temperature of $T_{\mathrm{eq}} = 1715$~K \citep{CortsZuleta2020}, making it an ideal target for atmospheric characterization through high-resolution spectroscopy. The IGRINS dataset analyzed here has also been used to benchmark other HR retrieval frameworks, namely the HR module of \texttt{POSEIDON} \citep{Wang2025} and the independent detrending and modeling pipeline of \citet{Bazinet2024}, and has been combined with the JWST/NIRSpec spectrum by \citet{Smith2024}. It therefore allows a comparison with several independent analyses of the same data. The system parameters adopted in this work are summarized in Table~\ref{tab:wasp77_params}, and are generally those reported in the reference publications used for the validation.
    	
    	\begin{table}[!ht]
    		\centering
    		\caption{System parameters for WASP-77Ab.}
    		\label{tab:wasp77_params}
    		
    		\renewcommand{\arraystretch}{1.5}
    		\setlength{\tabcolsep}{1pt}
    		
    		\begin{tabular}{lcc}
    			\toprule
    			Parameter & Value & Reference \\
    			\midrule
    			
    			\multicolumn{3}{c}{\textit{Planetary Parameters}} \\
    			\midrule
    			Radius ($R_J$) & 1.21 & \cite{Maxted2013} \\
    			Mass ($M_J$) & 1.76 & \cite{Bonomo2017} \\
    			Surface gravity (cm~s$^{-2}$) & 2979.6 & Derived \\
    			T. equilibrium (K) & 1715 & \cite{CortsZuleta2020} \\
    			
    			\midrule
    			\multicolumn{3}{c}{\textit{Stellar Parameters}} \\
    			\midrule
    			Radius ($R_\odot$) & 0.955 & \cite{Maxted2013} \\
    			Mass ($M_\odot$) & 1.002 & \cite{Maxted2013} \\
    			T. effective (K) & 5500 & \cite{Maxted2013} \\
    			$v_{\mathrm{sys}}$ (km/s) & 1.6845 & \cite{Maxted2013} \\
    			
    			\midrule
    			\multicolumn{3}{c}{\textit{Orbital Parameters}} \\
    			\midrule
    			$T_0$ ($\mathrm{BJD}_{\mathrm{TDB}}$) & 2458693.870688 & \cite{Kokori2023} \\
    			Period (days) & 1.360028949 & \cite{Kokori2023} \\
    			$K_p$ (km/s) & 192.08 & Derived \\
    			$K_s$ (km/s) & 0.322 & Derived \\
    			
    			\bottomrule
    		\end{tabular}
    	\end{table}
    	
    	\subsection{High Resolution}
            
        	\begin{figure*}
        		\centering
        		\includegraphics[width=0.8\textwidth]{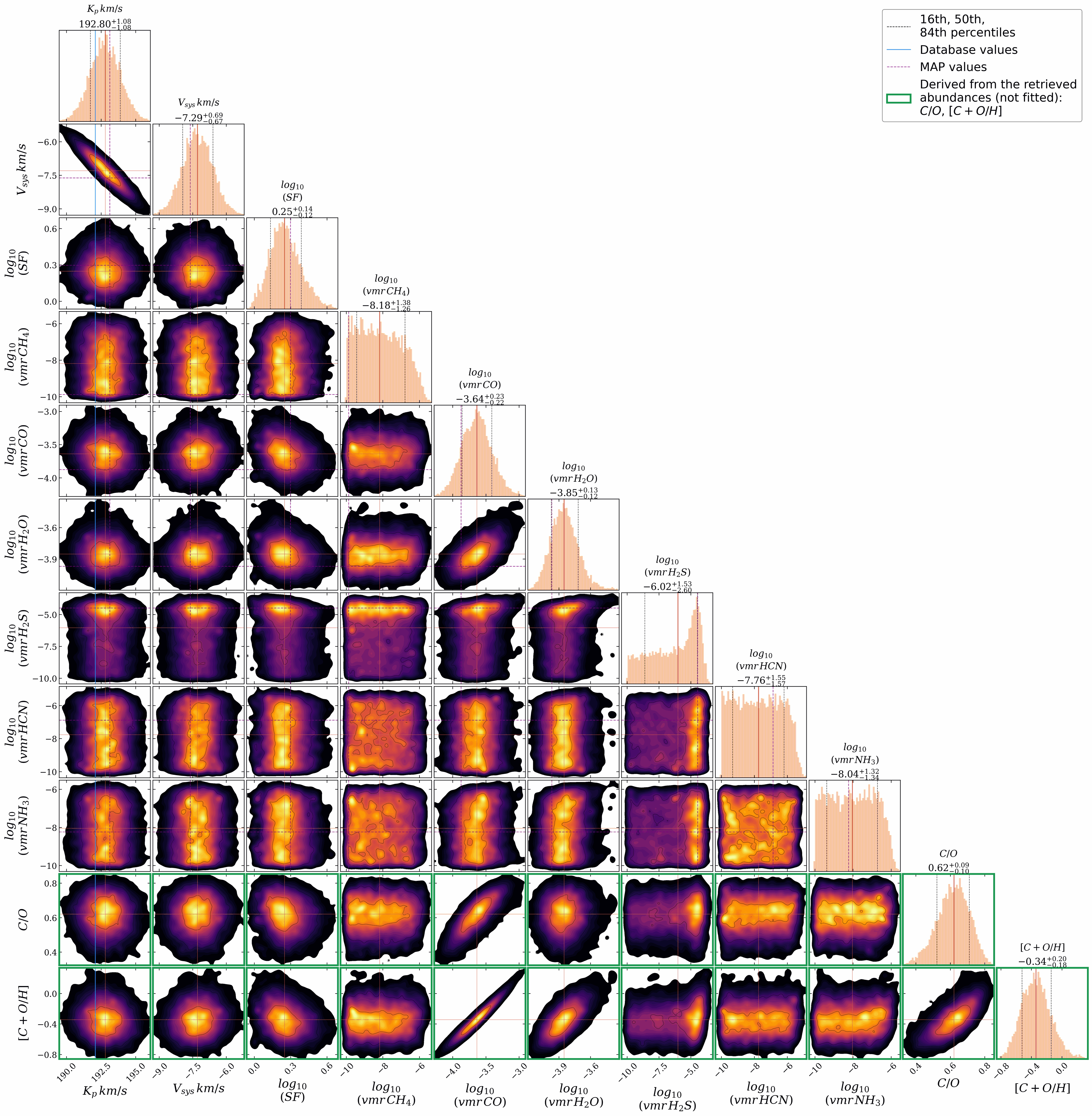}
        		\caption{Posterior distributions for the main retrieved parameters for HR only: $K_p$, RV correction, spectral scale factor, metallicity, C/O ratio, and the abundances of the molecules detected in the HR spectra. Dashed lines indicate the 16th, 50th, and 84th percentiles of the posterior distributions; the magenta dashed lines mark the MAP values; blue lines represent values from the database. Metallicity and C/O are derived from the retrieved abundances and are not fitted parameters. Their panels are framed in green. They are shown to display their correlations with the fitted parameters.}
        		\label{fig:retrieval_only_HR}
        	\end{figure*}	
            
        	To validate our HR results, we compared them with the findings of \cite{Line2021} and \cite{Smith2024}. In the latter, the analysis included three IGRINS nights: one pre-eclipse and two post-eclipse. However, the post-eclipse observations yielded weaker results than those from the pre-eclipse night. For consistency with \cite{Line2021}, we only employ the pre-eclipse data in the HR validation. As described in \cite{Line2021}, the dayside hemisphere of WASP-77Ab was observed for a single 4.7h continuous time-series sequence on 14 December 2020 with the Immersion GRating INfrared Spectrometer \citep[IGRINS;][]{Park2014,Mace2016} at the Gemini South Observatory located on Cerro Pachón, Chile. A total of 79 spectra were collected, spanning a phase ($\phi$) range from 0.32 to 0.47 (with $\phi = 0$ denoting the transit and $\phi = 0.5$ the secondary eclipse). The dataset is a 3D cube containing the reduced spectra at the different orbital phases, divided by orders. At this step, the orders are still uncorrected for their corresponding blaze functions. 

            The telluric removal was performed using the PCA algorithm and all three masking steps described in Section~\ref{sect:tell} were applied: the throughput threshold was set to $F_{\mathrm{TH}} = 0.3$, the telluric cutoff to $F_{\mathrm{cutoff}} = 0.8$, and the phase-variability factor to $\sigma_{\mathrm{factor}} = 3$, i.e., their default values. The blaze function was fitted and removed, and the optional subtraction of the average spectrum across phases was enabled. A fixed number of 4 PCA components was adopted for all orders. This choice was guided by preliminary tests with the tangent method (Section~\ref{sect:tell}), which yielded values consistently close to 4 across the different orders. The CCF maps in Figure \ref{fig:CCF} confirm the absence of significant telluric residuals, while some small stellar CO residuals remain visible; however, these can be effectively masked in radial velocity space during the cross-correlation analysis, as discussed in Section~\ref{sect:ccf_validation}. The VMR values quoted in the caption of Figure~\ref{fig:CCF} are not independently fitted. They are the equilibrium-chemistry values obtained for the forward models used to generate the CCF templates, described in Section~\ref{sect:ccf_validation}. Figure \ref{fig:telluric_removal} shows the masking and PCA results for order 40.

    	\subsubsection{Cross-Correlation function analysis}
            \label{sect:ccf_validation}
        	To compare our CCF results with those of \cite{Smith2024} and \cite{Line2021}, we generated three forward models matching the molecular species reported as detected in those works.

            All three forward models share the same atmospheric parameters: equilibrium chemistry with sub-solar metallicity ($[\text{M/H}]_\odot = -0.5$) and C/O $= 0.59$ ($\log(\text{C/O}) = -0.229$), and a non-inverted Double Isothermal temperature profile, with $T_\text{bot} = 2000\,\text{K}$ at $\log_{10} P_\text{bot} = -1.0$ and $T_\text{top} = 1100\,\text{K}$ at $\log_{10} P_\text{top} = -4.0$ (pressures in bar), computed on the default grid of 100 layers between $\log_{10} P = -9$ and 2. The background atmosphere is composed of H$_2$ and He with bulk volume mixing ratios VMR(H$_2$) $= 0.858$ and VMR(He) $= 0.141$. The three models differ only in their absorbing species: Model~1 includes only H$_2$O, Model~2 includes only CO, and Model~3 includes both species simultaneously.

            These atmospheric parameters were set manually, as generic templates for the detection of H$_2$O and CO, with metallicity and C/O close to the values of \cite{Line2021}, and are not the outcome of an independent fit to the data. The temperature of the templates decreases with altitude, as in the profiles retrieved for this planet by \cite{Line2021}, \cite{Smith2024}, and in Section~\ref{sect:HRret}, so their molecular lines are in absorption.

        	In GUIBRUSHR, it is possible to mask specific ranges of orbital phases or radial velocities, or both, in order to exclude contaminated regions of the CCF map. As shown in the upper-right panel of Figure~\ref{fig:CCF}, we applied a mask at $-10 < v_\text{rad} < 20\,\text{km\,s}^{-1}$ to show the GUIBRUSHR masking procedures that can be used to exclude possible stellar/telluric residuals persisting after the PCA-based systematics removal. This range primarily targets residual telluric lines, which are essentially stationary at $v_\text{rad} \approx 0\,\text{km\,s}^{-1}$ in the terrestrial rest frame. Residual stellar lines are instead governed mainly by the barycentric and systemic velocity of the system, so unless the systemic velocity is particularly large, they also fall within this same region. This is especially true for WASP-77Ab, whose systemic velocity is only $v_\text{sys} = 1.6845\,\text{km\,s}^{-1}$ \citep{Maxted2013} (Table~\ref{tab:wasp77_params}). The interval is deliberately asymmetric around zero, illustrating that the masked region need not be centered or symmetric: it can be shaped to match whatever residual pattern is actually visible in the CCF map for the dataset at hand.

    	\subsubsection{Atmospheric Retrieval}
        	\label{sect:HRret}
            
        	The retrieval adopts a free-chemistry parameterization, the six-parameter $P$--$T$ profile of \citet{Madhusudhan2009}, and an atmosphere discretized into 100 layers spanning $\log_{10} P = -7$ to $2$~bar; the complete list of priors, fixed values and model settings is given in Table~\ref{tab:appendixC}. This range is narrower than the default of Section~\ref{sect:rt} ($\log_{10} P = -9$ to 2) and comparable to the range over which \cite{Line2021} tabulated their opacities ($\log_{10} P = -6$ to 2.5), also used by \cite{Smith2024}. The contribution functions of the best-fit model of the combined retrieval (Section~\ref{sect:combined}) show that the layers above $10^{-6}$~bar carry at most 4\% of the contribution at any wavelength of the HR model (at the native model resolution) and at most 0.3\% in any NIRSpec channel, and the top layer at $10^{-7}$~bar at most 0.1\% and 0.01\%, respectively. Layers at lower pressures, included in the default grid, would therefore contribute less than these fractions to the modeled spectra. It includes the two molecular absorbers tested in CCF: CO \citep[natural abundances line list;][]{Rothman2010} and H$_2$O \citep{Polyansky2018}. Additional species previously investigated by \cite{Line2021} and \cite{Smith2024}, namely CH$_4$ \citep{Hargreaves2020}, NH$_3$ \citep{Coles2019}, HCN \citep{Harris2006}, and H$_2$S \citep{Azzam2016}, were included too.
            Considering the $P_\mathrm{orb} = 1.36$~d and $R_p = 1.21\,R_J$ of WASP-77\,Ab, the $\omega = 2\pi/P_\mathrm{orb} \approx 4.62~\mathrm{d^{-1}}$ needed for the rotational convolution kernel (see Sect \ref{sect:convolution}) in base-10 log is $\omega_\mathrm{log} = \log_{10}(4.62) \approx 0.665$. Converting to SI ($\omega = 10^{0.665}/86400 \approx 5.35 \times 10^{-5}~\mathrm{s^{-1}}$) yields
            \begin{equation}
                \label{eq:wasp77_veq}
                v_\mathrm{eq} = \omega R_p \approx 4.6~\mathrm{km\,s^{-1}}.
            \end{equation}
            The total rotational kernel width $2 v_\mathrm{eq} \approx 9.2~\mathrm{km\,s^{-1}}$ is comparable to, and slightly larger than, the IGRINS instrumental FWHM at $R \approx 45\,000$ ($\approx 6.6~\mathrm{km\,s^{-1}}$): rotational broadening is therefore a leading-order effect to be modeled explicitly, not a sub-LSF correction.
    
        	\begin{table}[!ht]
        		\centering
        		\caption{Retrieved main parameters of HR only analysis compared with literature results.}
        		\label{tab:rethr}
        		
        		\renewcommand{\arraystretch}{1.5}
        		\setlength{\tabcolsep}{1pt}

                \begin{tabular}{lccc}
                    \toprule
                    Parameter & GUIBRUSHR & \cite{Line2021} & \cite{Smith2024} \\
                    \midrule
                    $K_p$ (km/s) & $192.80^{+1.08}_{-1.08}$ & $190.7^{+3.6}_{-3.4}$ & $190.84^{+0.85}_{-0.85}$ \\
                    RV offset (km/s) & $-7.29^{+0.69}_{-0.67}$ & $-7.7^{+5.3}_{-5.4}$ & $-5.27^{+0.51}_{-0.53}$ \\
                    $\log(\mathrm{SF})$ & $0.25^{+0.14}_{-0.12}$ & $-0.17^{+0.21}_{-0.11}$ & $0.15^{+0.52}_{-0.33}$ \\
                    $\log_{10}(\mathrm{vmr}_{\mathrm{CH_4}})$ & $< -6.22$ & $-9.3^{+1.8}_{-1.7}$ & $<-5.97$ \\
                    $\log_{10}(\mathrm{vmr}_{\mathrm{CO}})$ & $-3.64^{+0.23}_{-0.22}$ & $-3.77^{+0.18}_{-0.16}$ & $-3.81^{+0.19}_{-0.17}$ \\
                    $\log_{10}(\mathrm{vmr}_{\mathrm{H_2O}})$ & $-3.85^{+0.13}_{-0.12}$ & $-3.93^{+0.10}_{-0.09}$ & $-3.97^{+0.11}_{-0.11}$ \\
                    $\log_{10}(\mathrm{vmr}_{\mathrm{H_2S}})$ & $<-4.13$ & $-8.2^{+2.4}_{-2.4}$ & $<-4.45$ \\
                    $\log_{10}(\mathrm{vmr}_{\mathrm{HCN}})$ & $<-5.66$ & $-9.0^{+2.0}_{-1.9}$ & $<-5.69$ \\
                    $\log_{10}(\mathrm{vmr}_{\mathrm{NH_3}})$ & $<-6.24$ & $-9.0^{+1.9}_{-2.0}$ & $<-5.88$ \\
                    C/O & $0.62^{+0.09}_{-0.10}$ & $0.59^{+0.08}_{-0.08}$ & $0.59^{+0.07}_{-0.07}$ \\
                    $[(\mathrm{C+O})/\mathrm{H}]_\odot$ & $-0.34^{+0.20}_{-0.18}$ & $-0.48^{+0.13}_{-0.13}$ & $-0.53^{+0.16}_{-0.13}$ \\
                    \bottomrule
                \end{tabular}
        		
        	\end{table}
            
        	The HR retrieval yielded results consistent with the literature, as summarized in Table~\ref{tab:rethr}. Figure~\ref{fig:retrieval_only_HR} shows the constrained posterior distributions for the main parameters, particularly the abundances of CO and H$_2$O.
            The retrieved abundances, C/O, and metallicity are fully compatible with those reported by \cite{Line2021} and \cite{Smith2024}. The orbital velocities are discussed below. The complete posterior distribution is shown in Fig.~\ref{fig:full_retrieval_only_HR}. Cross-correlating the best-fit retrieved model with the observed IGRINS dataset yields a peak S/N of 11.5 near the expected position of the $K_p$--$V_{\mathrm{rest}}$ map, which is very similar to the right panels of Fig.~\ref{fig:CCF} and is not shown. This value is higher than the S/N$=9.5$ obtained in Section~\ref{sect:ccf_validation} for the forward model including the same two species (Model~3, Figure~\ref{fig:CCF}). The single-species templates from that same comparison (S/N$=9.4$ for H$_2$O only, S/N$=7.8$ for CO only) are not directly comparable, since each omits one of the two molecules actually present in the data. Model~3 was computed with parameters set a priori (Section~\ref{sect:ccf_validation}), including a metallicity and C/O close to those of \cite{Line2021}, whereas the best-fit model uses the abundances and the thermal profile retrieved from this dataset.
            The S/N values obtained with templates of different metallicity show that the CCF is not suited to model selection. Templates computed with the same thermal profile and a metallicity ten times solar ($[\mathrm{M/H}] = 1.0$, C/O $= 0.55$) give a higher peak S/N than the sub-solar ones: 10.7 for H$_2$O, 8.0 for CO, and 10.2 for H$_2$O and CO together. A selection based only on template matching and on the S/N of the CCF would therefore favor the 10$\times$ solar models. The Bayesian retrievals of the same dataset, which compare the depths and profiles of the model lines with the data through the likelihood, give instead sub-solar metallicities: $[(\mathrm{C+O})/\mathrm{H}]_\odot = -0.34^{+0.20}_{-0.18}$ in this work, $-0.48^{+0.13}_{-0.13}$ in \cite{Line2021}, and $-0.53^{+0.16}_{-0.13}$ in \cite{Smith2024} (Table~\ref{tab:rethr}). The retrieval of the NIRSpec data and the combined retrieval also give sub-solar values, $-0.34^{+0.33}_{-0.25}$ and $-0.42^{+0.15}_{-0.13}$ (Tables~\ref{tab:retlr} and \ref{tab:retcomb}).
            The retrieved $K_p$ and RV offset agree with those of \cite{Line2021} within 0.6$\sigma$ and 0.1$\sigma$, and differ from those of \cite{Smith2024} by 1.4$\sigma$ and 2.3$\sigma$. These marginal differences neglect the strong anticorrelation between the two parameters (correlation coefficient $-0.95$ in our posterior), so they do not give the significance of the joint difference. In addition, the orbital phases of the reduced spectra used here are lower by 0.00095 (1.9~min) than those listed by \cite{Smith2024} for the same 79 exposures. With $K_p$ fixed, this changes the predicted planetary radial velocity by 0.5 to 1.1~km~s$^{-1}$ across the sequence, which is comparable to the uncertainties on the RV offset and can therefore contribute to the difference.

        	The best-fit temperature profile is shown in red in Fig.~\ref{fig:all_pt}.

    	\subsection{Low Resolution}

            \begin{figure*}
                \centering
                \includegraphics[width=0.8\textwidth]{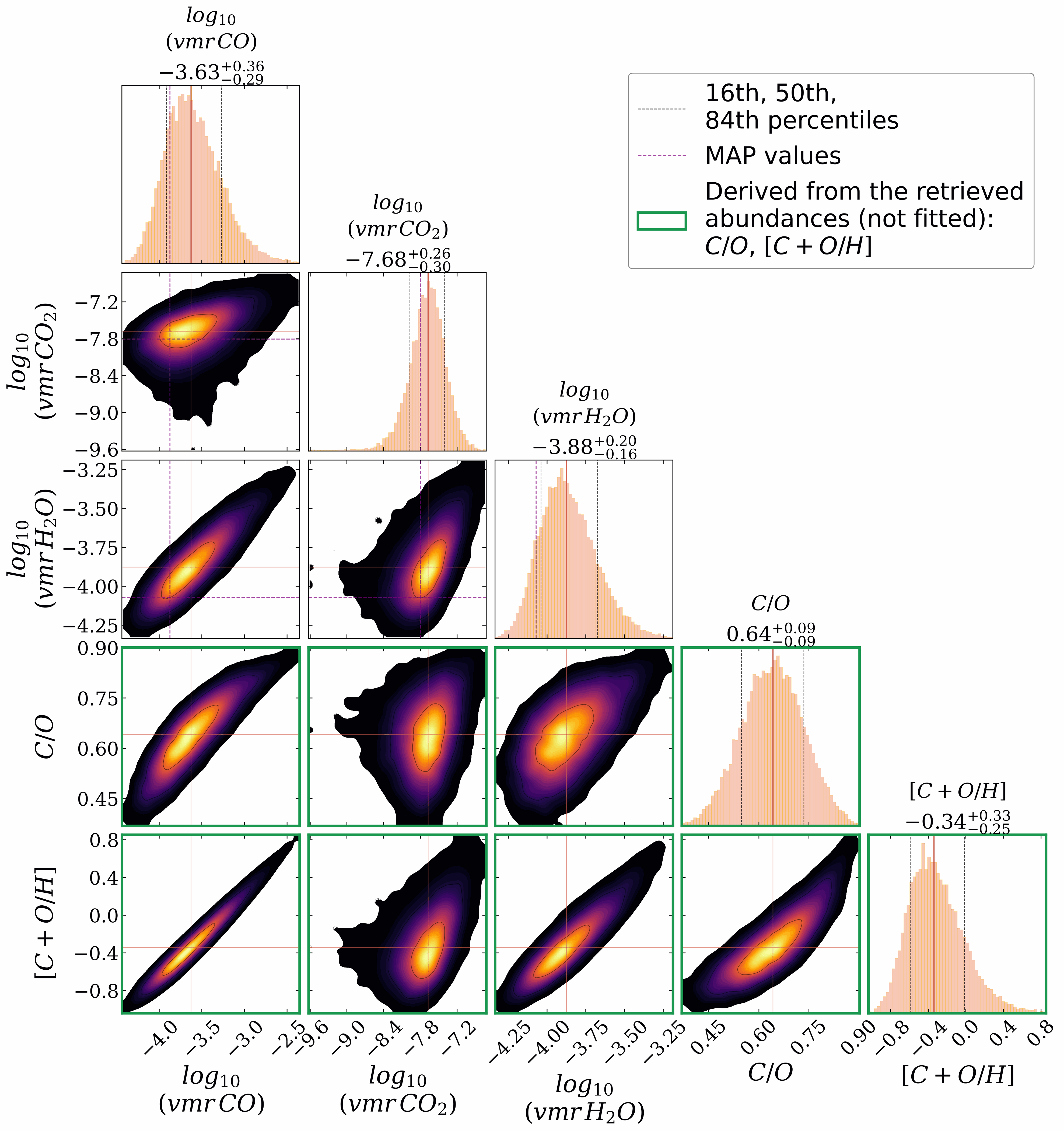}
                \caption{Posterior distributions for the main retrieved parameters for LR only: metallicity, C/O ratio, and the abundances of the primary molecules detected in the LR spectra. See Fig.\ref{fig:retrieval_only_HR} for the legend description.}
                \label{fig:retrieval_only_LR}
            \end{figure*}	
            
        	To validate our LR results, we compared them with the findings of \cite{August2023} and \cite{Smith2024}. The emission spectrum was originally published by \cite{August2023} and subsequently reanalyzed by \cite{Smith2024} as part of the combined multi-resolution retrieval. We adopted the same dataset to ensure a direct and consistent comparison with both works.
            
            The dayside emission spectrum of WASP-77Ab at LR was obtained by \cite{August2023}, who observed a secondary eclipse using the Near-Infrared Spectrograph \citep[NIRSpec;][]{Jakobsen2022} on board the James Webb Space Telescope (JWST).
            
            The observation was carried out on 2022 August 24--25, spanning 6.4~hr, in Bright Object Time Series (BOTS) mode using the G395H grating and F290LP filter combination \citep{Birkmann2022}. Two sensor chip assemblies provided continuous spectral coverage: NRS1 ($2.674$--$3.716~\mu$m) and NRS2 ($3.827$--$5.173~\mu$m). 
            
            The raw data were reduced using the \texttt{Eureka!} pipeline \citep{Bell2022}, which processes the observations through six sequential stages. The first two stages are based on the JWST Science Calibration Pipeline \citep[\texttt{jwst};][]{Bushouse2023} and handle detector-level corrections and ramp fitting. The subsequent stages perform background subtraction, spectral extraction, spectroscopic light-curve generation, and light-curve fitting \citep{August2023}.
        	
        	\subsubsection{Atmospheric Retrieval}
        	\label{sect:LRret}
        	
            	\begin{figure}[ht]
            		\centering
            		\includegraphics[width=\linewidth]{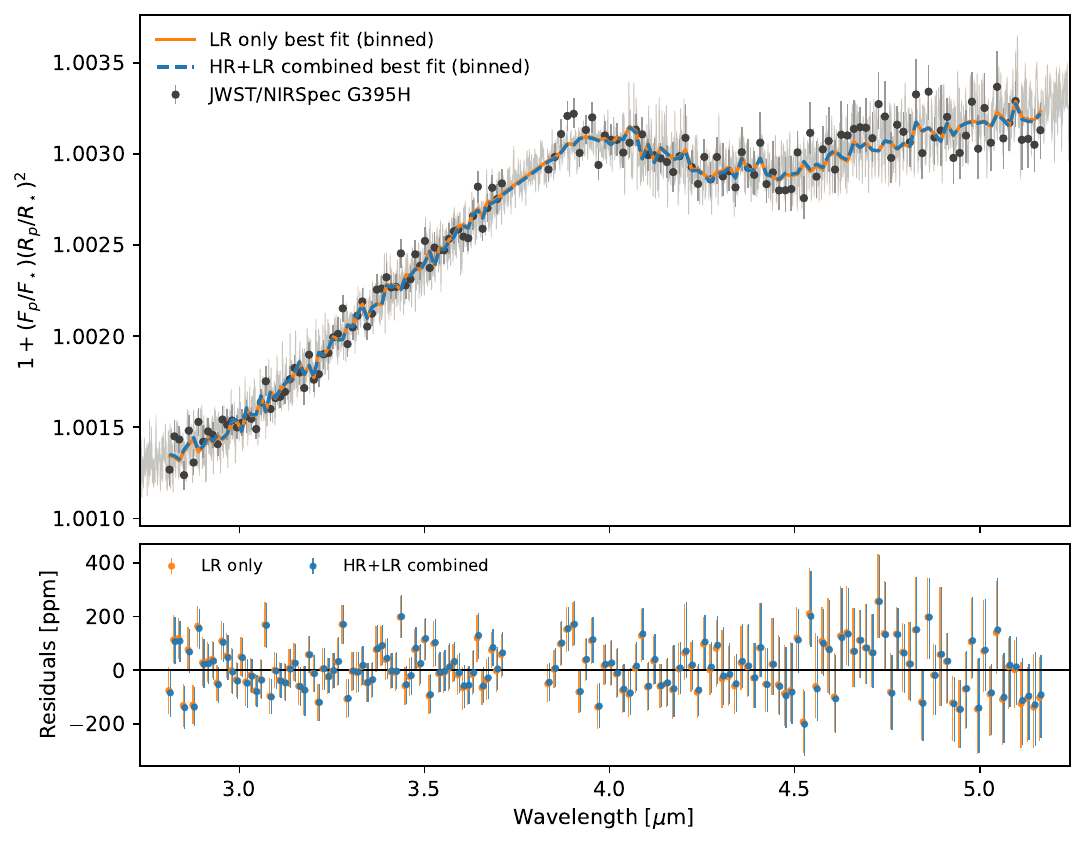}
            		\caption{Best-fit (MAP) models of the LR-only retrieval (orange, solid) and of the combined HR+LR retrieval (blue, dashed) overplotted on JWST datapoints \citep{August2023,Smith2024}. Thin lines show the models at the native resolution and thick lines the models binned to the data. The residuals of both fits are shown in the bottom panel, with a small horizontal offset between the two sets for readability.}
            		\label{fig:ret_only_LR_model}
            	\end{figure}
            	
            	The LR retrieval was performed following the same assumptions adopted for the HR analysis (Section~\ref{sect:HRret}): a free-chemistry approach, the same pressure grid spanning from $\log_{10} P = -7$ to $2$~bar with 100 layers, and the same \citet{Madhusudhan2009} $P$--$T$ profile parameterization (retrieved one plotted in orange in Fig.~\ref{fig:all_pt}). 
                
                The molecular inventory was extended to include CO$_2$ \citep{Yurchenko2020} in addition to CO and H$_2$O, to properly replicate the analysis by \cite{Smith2024} and \cite{August2023}.

            	As described in Section \ref{sect:overview}, \texttt{GUIBRUSHR} supports two opacity modes for LR retrievals: correlated-k and line-by-line. Both methodologies were tested in this work, yielding consistent results. To ensure a direct comparison with \cite{Smith2024} and \cite{August2023}, we present the line-by-line solution.

            	\begin{table}[!ht]
            		\centering
            		\caption{Retrieved main parameters of LR only analysis compared with literature results.}
            		\label{tab:retlr}
            		
            		\renewcommand{\arraystretch}{1.5}
            		\setlength{\tabcolsep}{1pt}
            		
            		\begin{tabular}{lccc}
            			\toprule
            			Parameter & GUIBRUSHR & \cite{August2023} & \cite{Smith2024} \\
            			\midrule
            			$\log_{10}(\mathrm{vmr}_{\mathrm{CO}})$ & $-3.63^{+0.36}_{-0.29}$ & $-4.58^{+0.27}_{-0.24}$ & $-3.73^{+0.55}_{-0.52}$ \\
            			$\log_{10}(\mathrm{vmr}_{\mathrm{CO_2}})$ & $<-7.23$ & $<-7.50$ & $<-6.34$ \\
            			$\log_{10}(\mathrm{vmr}_{\mathrm{H_2O}})$ & $-3.88^{+0.20}_{-0.16}$ & $-4.26^{+0.14}_{-0.10}$ & $-3.80^{+0.34}_{-0.28}$ \\
            			C/O & $0.64^{+0.09}_{-0.09}$ & $0.36^{+0.09}_{-0.10}$ & $0.54^{+0.15}_{-0.16}$ \\
            			$[(\mathrm{C+O})/\mathrm{H}]_\odot$ & $-0.34^{+0.33}_{-0.25}$ & $-0.91^{+0.16}_{-0.24}$ & $-0.42^{+0.49}_{-0.42}$ \\
            			\bottomrule
            		\end{tabular}
            	\end{table}		
            	
            	The LR retrieval evaluated at the Maximum A Posteriori (MAP) estimate yielded a reduced chi-squared of $\chi^2_{MAP}/dof=0.8481$, when excluding the beta parameter, and $\chi^2_{MAP}/dof=1.1022$ when including it. The retrieved parameters (Fig.~\ref{fig:retrieval_only_LR}) are fully compatible with \cite{Smith2024} (Table~\ref{tab:retlr}). The complete posterior distribution is shown in Fig.~\ref{fig:full_retrieval_only_LR}, while the best-fit models overplotted on the datapoints are shown in Fig.~\ref{fig:ret_only_LR_model}. For reference, the posterior distribution obtained with the correlated-k approach at $R = 2000$ is reported in Fig.~\ref{fig:full_retrieval_only_LR_ck}.

        	\subsection{Combining low and high resolutions}	
                \label{sect:combined}
                Combining HR and LR observations within a joint retrieval framework (computing the joint log-likelihood as in Eq.~(\ref{eq:final})) allows each technique to compensate for the limitations of the other, with HR providing unambiguous molecular identification through Doppler-resolved line detections and LR constraining the continuum level relative to the star, as demonstrated by the combined HR+LR retrieval of WASP-77Ab by \cite{Smith2024}, which serves as the reference for the validation presented in this section.

\begin{figure}[ht]
                	\centering
                	\includegraphics[width=0.9\linewidth]{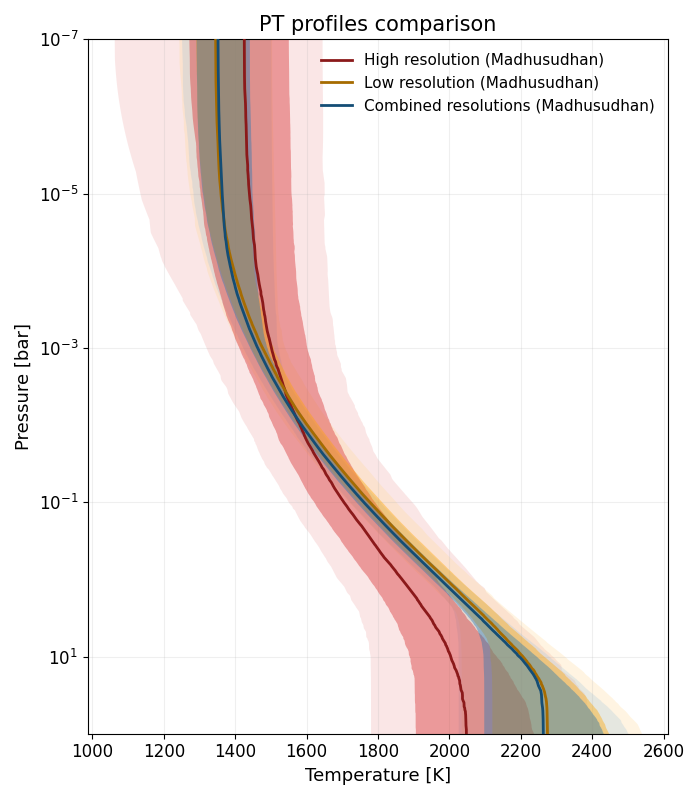}
                	\caption{Comparison of the pressure-temperature profiles retrieved from the three retrieval setups. Red: high-resolution only; orange: low-resolution only; blue: combined resolutions. Solid lines show the median profiles, while the darker and lighter shaded areas mark the 1$\sigma$ and 2$\sigma$ confidence intervals, respectively.}
                	\label{fig:all_pt}
                \end{figure}

\begin{figure*}
            		\centering
            		\includegraphics[width=\textwidth]{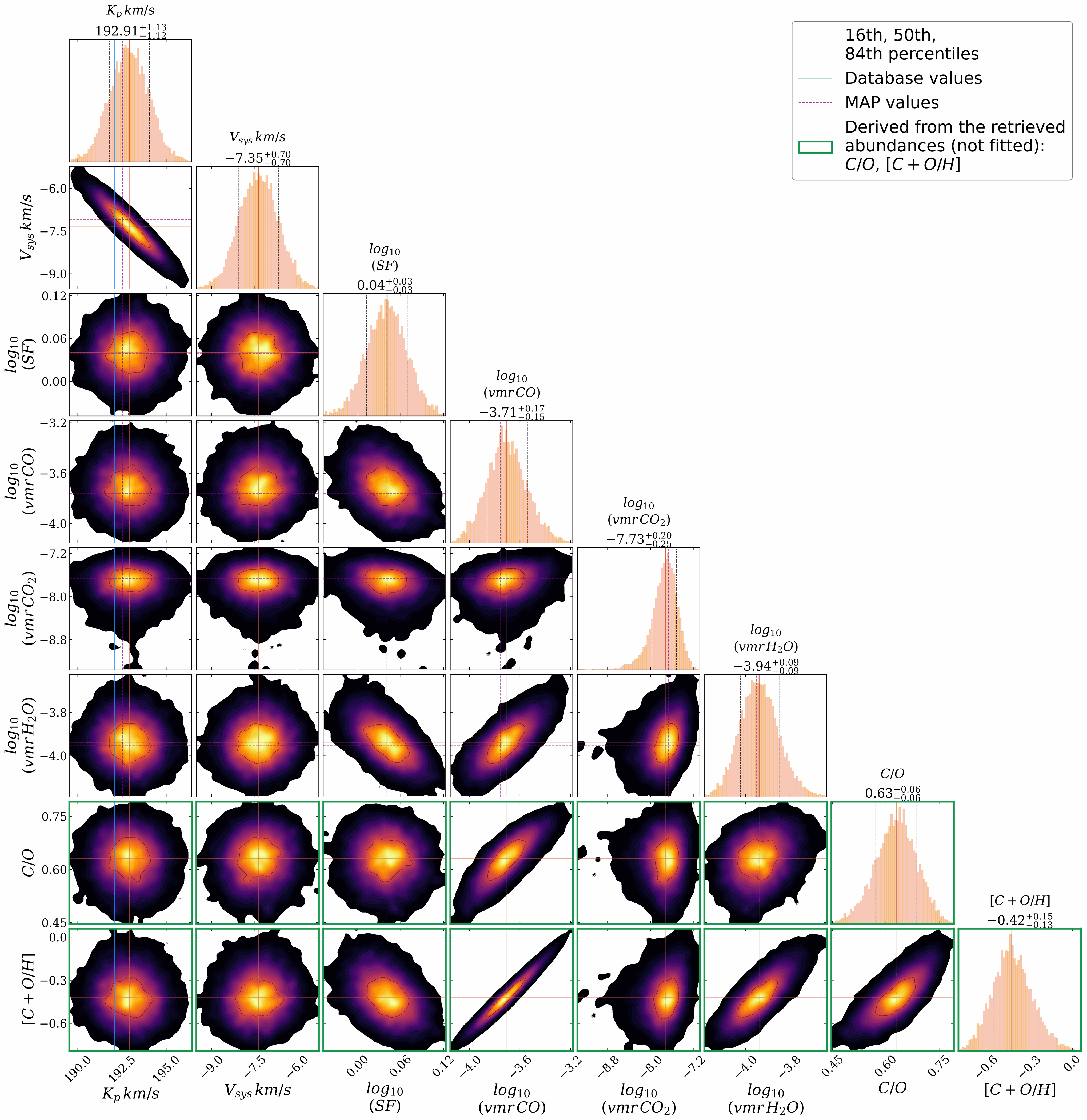}
            		\caption{Posterior distributions for the main retrieved parameters for combined resolution: $K_p$, radial velocity correction, spectral scale factor, metallicity, C/O ratio, and the abundances of the primary molecules detected. See Fig.~\ref{fig:retrieval_only_HR} for the legend description.}
            		\label{fig:retrieval_combined}
            	\end{figure*}

            	The HR retrieval settings replicate those of the standalone HR retrieval (Section \ref{sect:HRret}), and likewise the LR settings match those of the LR-only analysis (Section \ref{sect:LRret}).         	
            	Figure~\ref{fig:retrieval_combined} shows the posterior distributions of the main parameters; a comparison with the values reported by \cite{Smith2024} is provided in Table \ref{tab:retcomb}, suggesting broad compatibility between the two sets of results. The blue plot in Figure~\ref {fig:all_pt} shows the pressure--temperature profile resulting from the best-fit model.           	
            	The complete posterior distribution is reported in Figure~\ref{fig:full_retrieval_combined}.
            	Cross-correlating the best-fit HR model with the IGRINS dataset yields a peak S/N of 11.0 near the expected position.
            	Fig.~\ref{fig:ret_only_LR_model} shows the best-fit LR model of the combined retrieval, together with that of the LR-only retrieval, overplotted on the NIRSpec datapoints, with the residuals of both. 
                The model evaluated at the MAP estimate yielded a reduced chi-squared of $\chi^2_{MAP}/dof=0.8774$, when excluding the beta parameter, and $\chi^2_{MAP}/dof=1.0857$ when including it. For reference, the posterior distribution obtained with the correlated-k approach at $R = 2000$ for the LR dataset is reported in Fig.~\ref{fig:full_retrieval_combined_ck}.

            	\begin{table}[!ht]
            		\centering
            		\caption{Retrieved main parameters of the combined analysis compared with literature results.}
            		\label{tab:retcomb}
            		
            		\renewcommand{\arraystretch}{1.5}
            		\setlength{\tabcolsep}{6pt}
            		
            		\begin{tabular}{lcc}
            			\toprule
            			Parameter & GUIBRUSHR & \cite{Smith2024} \\
            			\midrule
            			$K_p$ (km/s) & $192.91^{+1.13}_{-1.12}$ & $190.81^{+0.75}_{-0.78}$ \\
            			RV offset (km/s) & $-7.35^{+0.70}_{-0.70}$ & $-5.27^{+0.48}_{-0.47}$ \\
            			$\log(\mathrm{SF})$ & $0.04^{+0.03}_{-0.03}$ & $0.03^{+0.04}_{-0.04}$ \\
            			$\log_{10}(\mathrm{vmr}_{\mathrm{CO}})$ & $-3.71^{+0.17}_{-0.15}$ &$-3.91^{+0.13}_{-0.13}$ \\
                        $\log_{10}(\mathrm{vmr}_{\mathrm{CO_2}})$ & $<-7.40$ & $<-7.25$ \\
            			$\log_{10}(\mathrm{vmr}_{\mathrm{H_2O}})$ & $-3.94^{+0.09}_{-0.09}$ & $-4.02^{+0.07}_{-0.06}$ \\
            			C/O & $0.63^{+0.06}_{-0.06}$ & $0.57^{+0.06}_{-0.06}$ \\
            			$[(\mathrm{C+O})/\mathrm{H}]_\odot$ & $-0.42^{+0.15}_{-0.13}$ & $-0.53^{+0.16}_{-0.13}$ \\
            			\bottomrule
            		\end{tabular}
                \end{table}

    \section{Conclusions}
        \label{sec:conclusions}
    	
    	We have presented \texttt{GUIBRUSHR}, a comprehensive Python tool for end-to-end atmospheric characterization of exoplanets, supporting both high- and low-resolution spectroscopic datasets within a unified, multi-instrument framework. The software integrates telluric removal, forward modeling, cross-correlation analysis, and Bayesian atmospheric retrievals into a single graphical interface backed by a local SQLite3 database, ensuring an organized and reproducible workflow.
    	
    	The tool has been validated by replicating the published results for the hot Jupiter WASP-77Ab across three distinct retrieval configurations: HR-only using IGRINS data, LR-only using JWST/NIRSpec data, and the combined HR+LR analysis. In all cases, the retrieved atmospheric parameters (including molecular abundances of CO and H$_2$O, the C/O ratio, and the atmospheric metallicity) are fully consistent with the findings of \cite{Line2021}, \cite{August2023}, and \cite{Smith2024}. The CCF analyses further confirm the detection of the expected molecular species at the predicted planetary radial velocity, demonstrating the reliability of the entire pipeline from spectral processing to atmospheric inference.
    	
    	The key strengths of \texttt{GUIBRUSHR} can be summarized as follows: (i) the graphical interface simplifies the execution of all the operations, specifically atmospheric retrievals, enabling users to manage complex workflows without the overhead of manual configuration files; (ii) the multi-resolution framework allows for the synergistic exploitation of HR and LR datasets, capturing complementary atmospheric information; (iii) its multi-instrument architecture facilitates the seamless integration of data from diverse spectrographs; (iv) diverse scenarios can be easily explored by adjusting parameters and initiating runs with a single click; (v) the integrated environment ensures internal consistency, mitigating the risk of errors arising from manual data handling.
    	
    	Looking ahead, \texttt{GUIBRUSHR} is under active development. Planned improvements include the complete integration of \texttt{PyratBay} \citep{Cubillos2021} in a GPU-accelerated framework \citep{Guilluy2026}, the implementation of alternative telluric removal algorithms and Bayesian sampling methods, and support for user-defined plugins. The tool is also being designed to accommodate future datasets from upcoming facilities such as ANDES at the ELT \citep{Marconi2024} and the ARIEL space mission \citep{Tinetti2018}, which will dramatically expand the volume of exoplanetary atmospheric observations.

	\section*{Contact}
	
	For questions, bug reports, or technical assistance, please use the repository on \href{https://www.ict.inaf.it/gitlab/guibrushr/guibrushr}{GitLab} or contact the authors at the following emails:
	
	\begin{itemize}
		\item \textbf{Francesco Amadori}, main developer and co-creator of the tool, at \href{mailto:francesco.amadori@inaf.it}{francesco.amadori@inaf.it} or \href{mailto:francesco.amadori.97.astro@gmail.com}{francesco.amadori.97.astro@gmail.com}
		\item \textbf{Paolo Giacobbe}, creator of the project, at \href{mailto:paolo.giacobbe@inaf.it}{paolo.giacobbe@inaf.it}
	\end{itemize}

	\section*{Software Availability and notes}
    
	Many minor and major updates, as well as the introduction of new modules and improvements, will be implemented in the near future, particularly in response to community suggestions and requests. Given the extensive nature of the software and its many submodules, minor bugs that have not yet been identified or resolved in the current publication version (1.0) cannot be excluded. It is therefore important to report any malfunctions and/or questions regarding the software, giving us the opportunity to address them. Following the publication of this software, frequent updates will be implemented for both bug fixes and improvements. Users should always refer to the \href{https://www.ict.inaf.it/gitlab/guibrushr/guibrushr/-/blob/main/GUIBRUSHR_Manual.pdf}{Manual} in the repository, which will be continuously updated to reflect new implementations and modifications.
	
	To install the software, follow the instructions provided in the \href{https://www.ict.inaf.it/gitlab/guibrushr/guibrushr/-/blob/main/README.md?ref_type=heads}{README}. Repository information and a brief installation guide are given in Appendix~\ref{ap:ap2}.
	\texttt{GUIBRUSHR} is publicly available under the GNU General Public License v3.0 at the following links:
	\begin{itemize}
		\item \href{https://www.ict.inaf.it/gitlab/guibrushr/guibrushr}{GitLab repository}
        \item \href{https://guibrushr.readthedocs.io/en/latest/}{ReadTheDocs} 
        \item \href{https://pypi.org/project/guibrushr/}{PyPI}
		\item \href{https://zenodo.org/records/21888697}{Zenodo} \citep{amadori_zenodo}
	\end{itemize}
	
	\section*{Software packages}
    	This work made use of the following open-source software packages:
    	\texttt{Python} \citep{python};
    	\texttt{NumPy} \citep{numpy};
    	\texttt{SciPy} \citep{scipy};
    	\texttt{Matplotlib} \citep{matplotlib};
    	\texttt{pandas} \citep{reback2020pandas};
    	\texttt{Astropy} \citep{astropy2022};
    	\texttt{barycorrpy} \citep{Kanodia2018};
    	\texttt{celerite} \citep{celerite};
    	\texttt{petitRADTRANS} \citep{Molliere2019, prt2};
    	\texttt{PyratBay} \citep{Cubillos2021};
    	\texttt{RadVel} \citep{radvel};
    	\texttt{chemcat} \citep{Cubillos2026}.
	
	\section*{Acknowledgments}
	
	This work is supported by the Fondazione ICSC, Spoke 3 Astrophysics and Cosmos Observations, National Recovery and Resilience Plan (Piano Nazionale di Ripresa e Resilienza, PNRR) Project ID CN 00000013 ``Italian Research Center on High-Performance Computing, Big Data, and Quantum Computing'' funded by MUR Missione 4 Componente 2 Investimento 1.4: Potenziamento strutture di ricerca e creazione di ``campioni nazionali di R\&S (M4C2-19)'' - Next Generation EU (NGEU).
	
	The authors acknowledge financial contribution from the European Union - Next Generation EU RRF M4C2 1.1 PRIN MUR 2022 project 2022CERJ49 (ESPLORA).

	This work is based in part on observations made with the NASA/ESA/CSA James Webb Space Telescope. The data were obtained from the Mikulski Archive for Space Telescopes (MAST) at the Space Telescope Science Institute, which is operated by the Association of Universities for Research in Astronomy, Inc., under NASA contract NAS 5-03127 for JWST. These observations are associated with program \#1274 (PI: J. Lunine). The JWST/NIRSpec spectrum analyzed here is the one published by \citet{August2023}, as distributed in the Atmospheric Spectroscopy Table of the NASA Exoplanet Archive \citep{Christiansen2025, NEAAtmSpec}, and the underlying observations can be accessed via \href{https://doi.org/10.17909/3fmp-zj55}{doi:10.17909/3fmp-zj55}.

	Based on observations obtained at the international Gemini Observatory (Program ID GS-2020B-Q-249, PI: J. Zalesky), a program of NSF NOIRLab, which is managed by the Association of Universities for Research in Astronomy (AURA) under a cooperative agreement with the U.S. National Science Foundation on behalf of the Gemini Observatory partnership: the U.S. National Science Foundation (United States), National Research Council (Canada), Agencia Nacional de Investigaci\'{o}n y Desarrollo (Chile), Ministerio de Ciencia, Tecnolog\'{i}a e Innovaci\'{o}n (Argentina), Minist\'{e}rio da Ci\^{e}ncia, Tecnologia, Inova\c{c}\~{o}es e Comunica\c{c}\~{o}es (Brazil), and Korea Astronomy and Space Science Institute (Republic of Korea). This work used the Immersion Grating Infrared Spectrometer (IGRINS) that was developed under a collaboration between the University of Texas at Austin and the Korea Astronomy and Space Science Institute (KASI) with the financial support of the US National Science Foundation under grants AST-1229522 and AST-1702267, of the University of Texas at Austin, and of the Korean GMT Project of KASI.

	This research has made use of the NASA Exoplanet Archive, which is operated by the California Institute of Technology, under contract with the National Aeronautics and Space Administration under the Exoplanet Exploration Program.

	\bibliographystyle{aasjournal}
	\bibliography{oja_template}

    	\hbox{}
    	\clearpage
	
	\begin{appendix}
		
		\setcounter{figure}{0}
		\renewcommand{\thefigure}{A.\arabic{figure}}
		
		\section{Appendix A: Extra figures}
		See Fig.\ref{fig:retrieval_only_HR} for the legend description.
		
		\label{ap:ap}
		\begin{figure}[!ht]
			\centering
			\includegraphics[width=\textwidth]{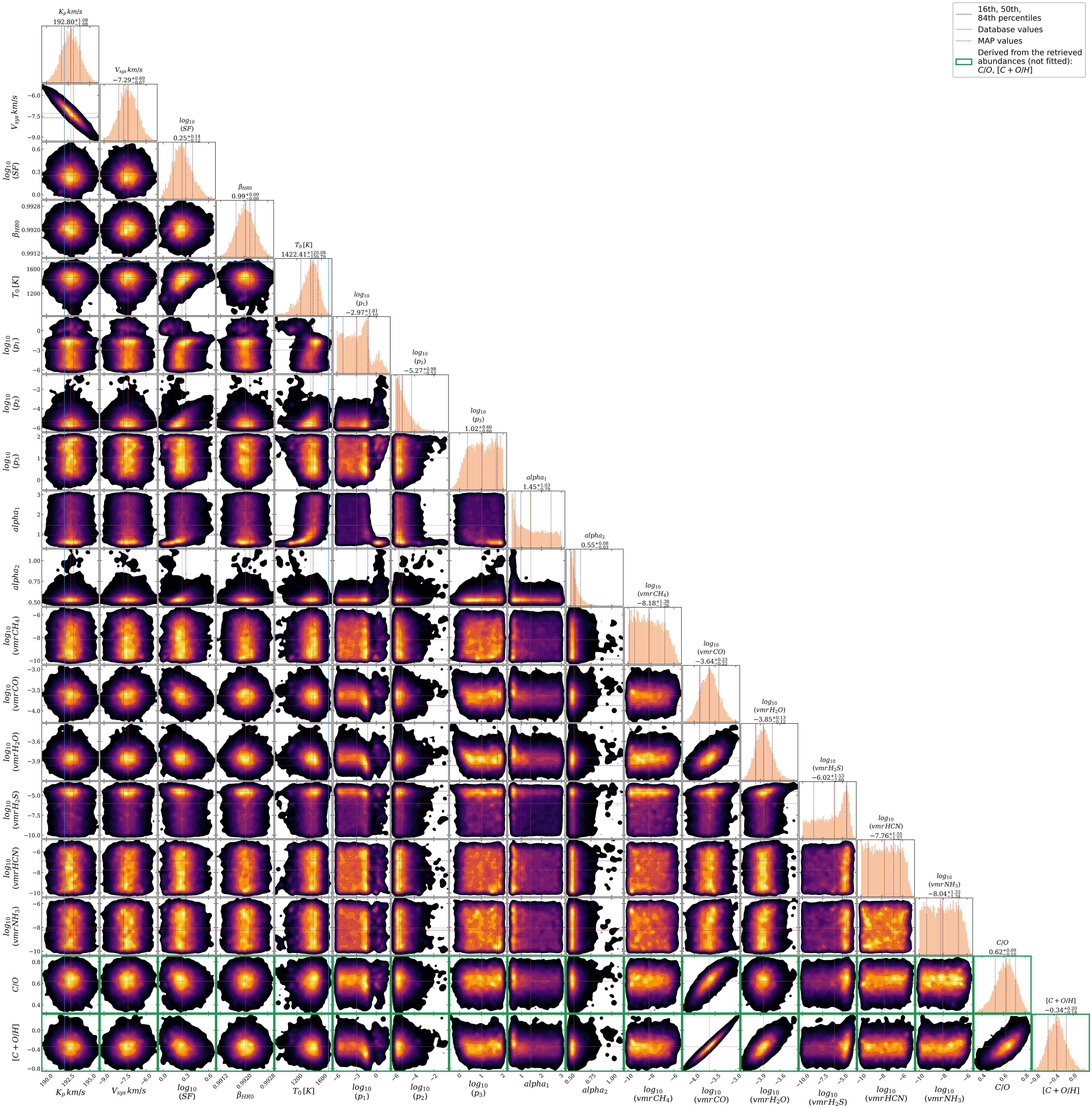}
			\caption{Complete posterior distributions for the retrieved parameters at HR only. }
			\label{fig:full_retrieval_only_HR}
		\end{figure}
		
		\clearpage
		
		\begin{figure}[!ht]
			\centering
			\includegraphics[width=\textwidth]{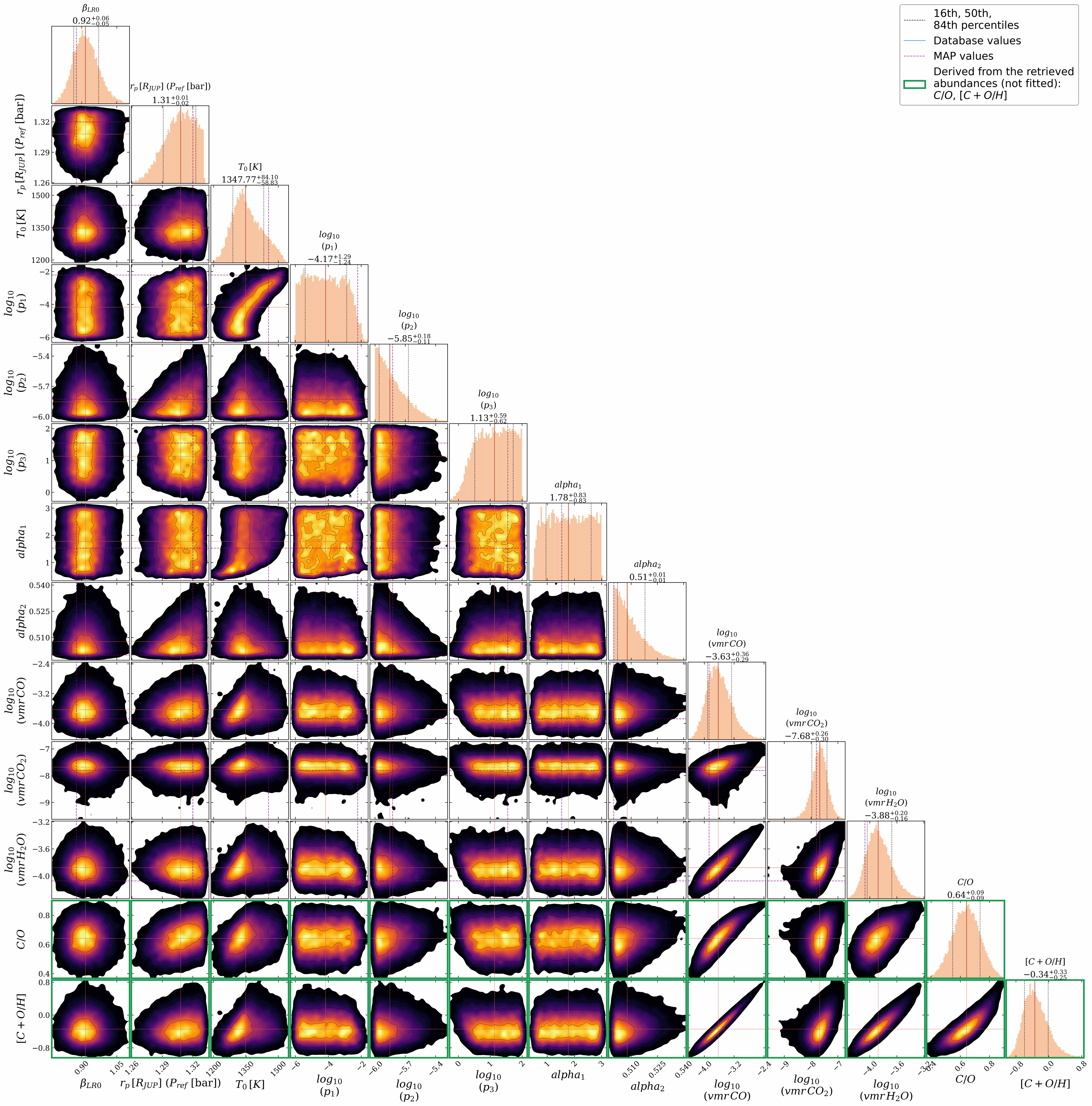}
			\caption{Complete posterior distributions for the retrieved parameters at LR only.}
			\label{fig:full_retrieval_only_LR}
		\end{figure}
		
		\clearpage
		
		\begin{figure}[!ht]
			\centering
			\includegraphics[width=\textwidth]{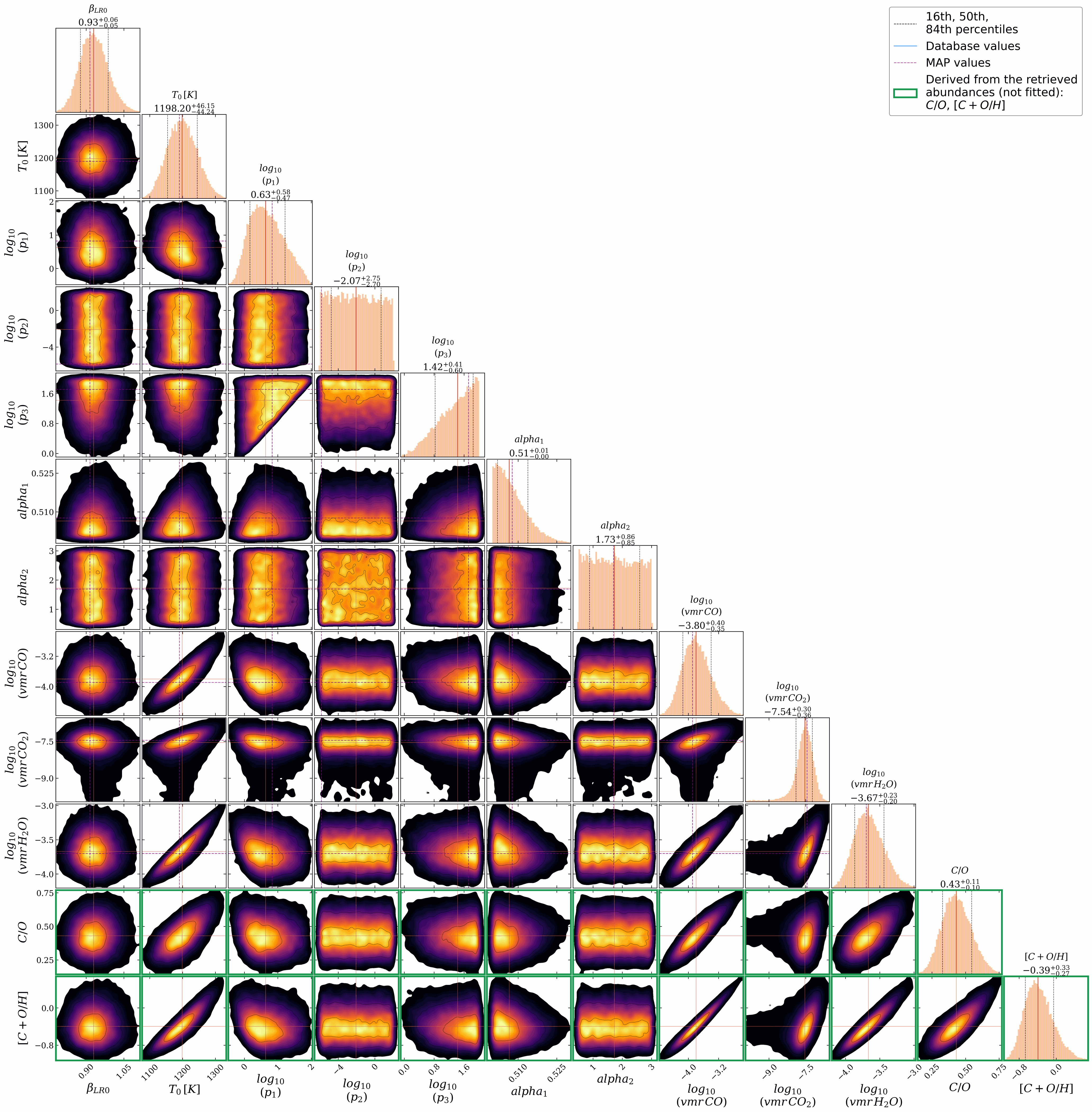}
			\caption{Complete posterior distributions for the retrieved parameters at LR only using the correlated-k.}
			\label{fig:full_retrieval_only_LR_ck}
		\end{figure}
		
		\clearpage
		
		\begin{figure}[!ht]
			\centering
			\includegraphics[width=\textwidth]{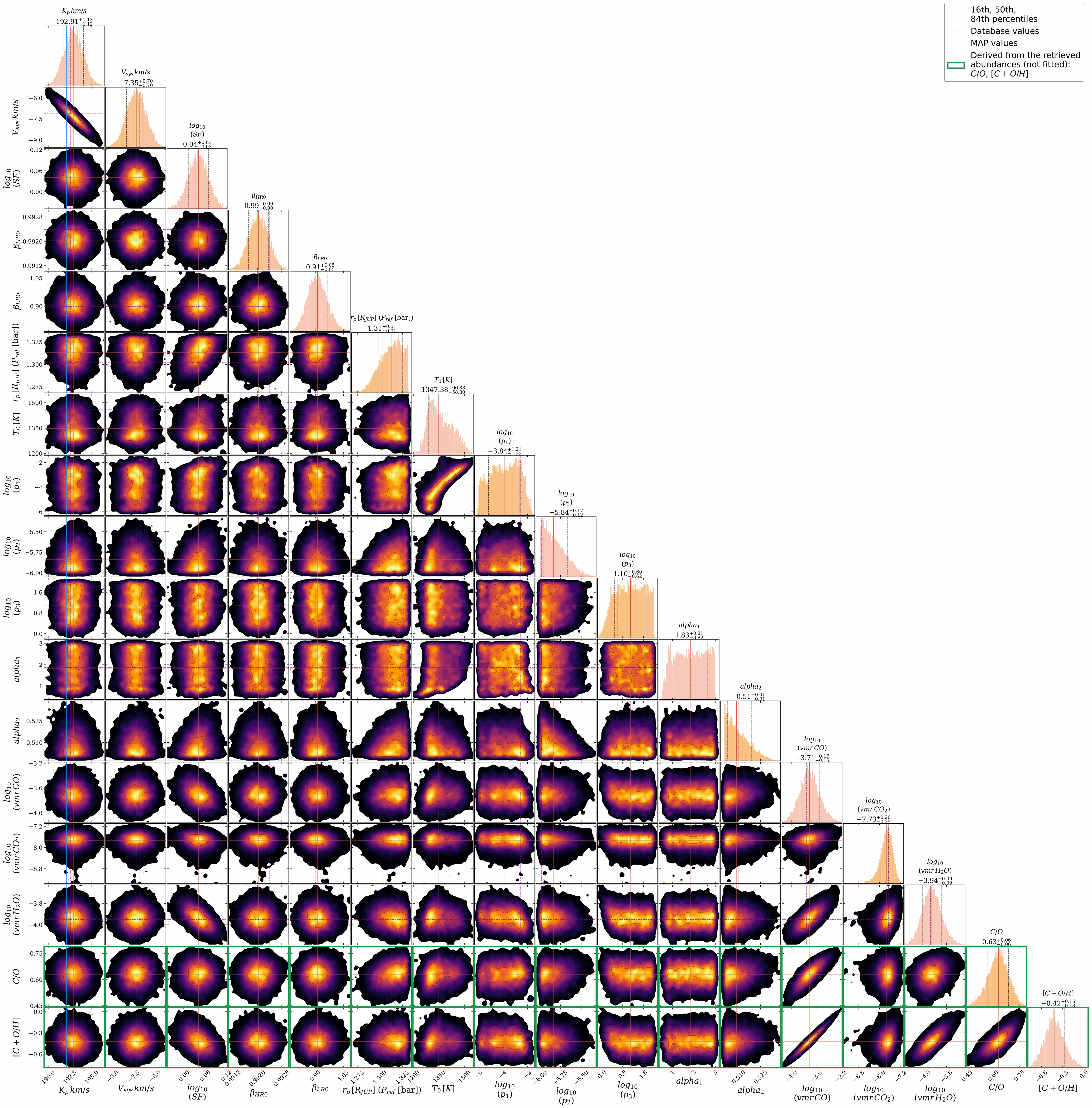}
			\caption{Complete posterior distributions for the retrieved parameters at combined resolution.}
			\label{fig:full_retrieval_combined}
		\end{figure}
        
		\clearpage

        \begin{figure}[!ht]
			\centering
			\includegraphics[width=\textwidth]{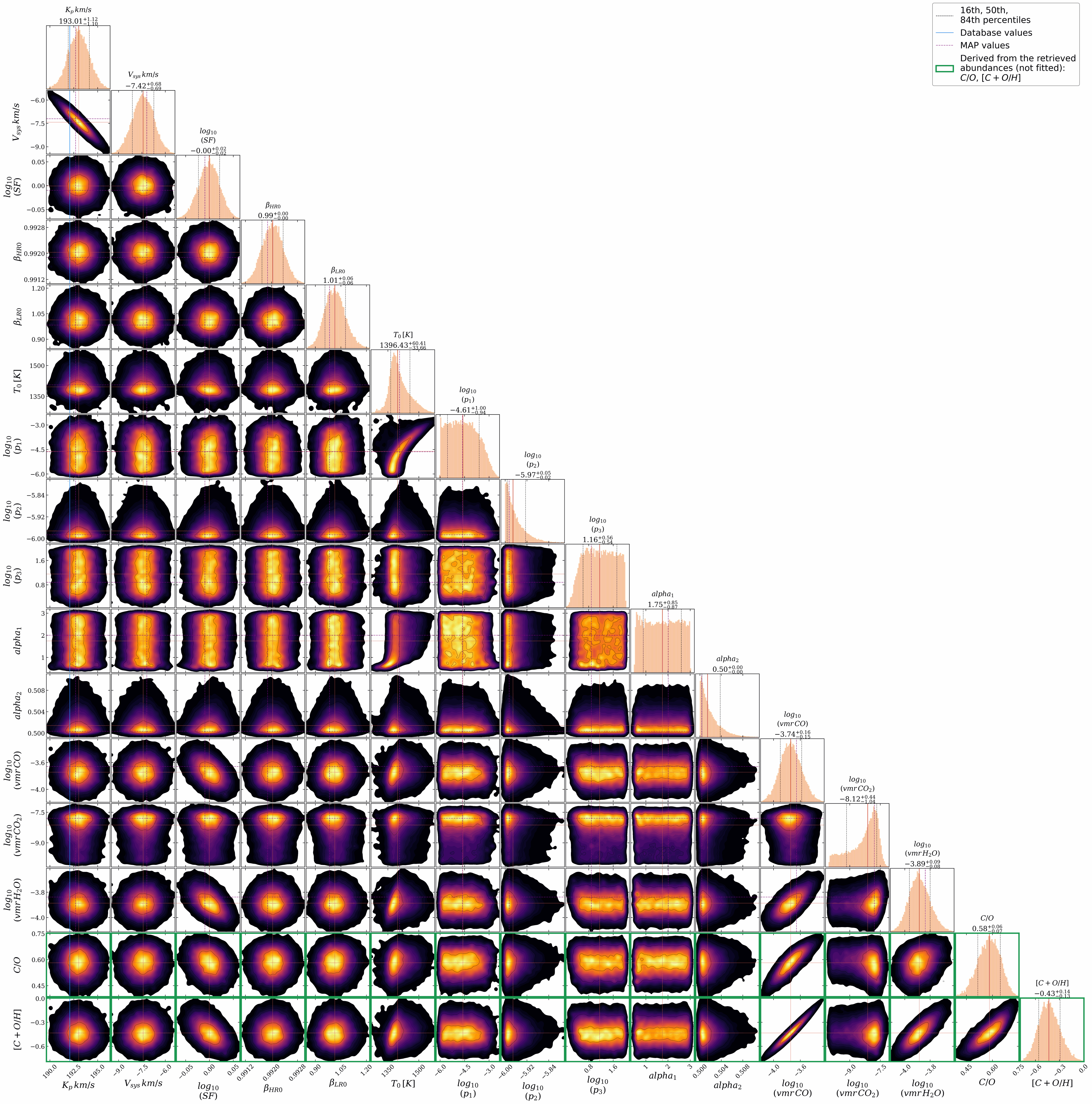}
			\caption{Complete posterior distributions for the retrieved parameters at combined resolution using the correlated-K for the LR dataset.}
			\label{fig:full_retrieval_combined_ck}
		\end{figure}

        \clearpage      
            
        \begin{sidewaystable*}
            \section{Appendix B: Retrieval parameters and configuration}
            \label{ap:ap3}
                \centering
                \caption{Priors, fixed values, retrieved posteriors and model configuration for the five WASP-77Ab retrievals. \\ 
                Fitted parameters are quoted as the median of the posterior with errors from the 16th and 84th percentiles; \\ 
                unconstrained molecular abundances are quoted as 95th-percentile upper limits. $\mathcal{U}(a,b)$ denotes a uniform prior between $a$ and $b$; \\
                \textit{fixed} marks a parameter held constant in that retrieval, and \textemdash{} one that is not part of the corresponding model.}
                \label{tab:appendixC}
            
                \renewcommand{\arraystretch}{1.05}
                \setlength{\tabcolsep}{3pt}
                \scriptsize
            
                \begin{tabular}{lcccccc}
                    \toprule
                    Parameter & Prior / Fixed value & HR only & LR only (lbl) & LR only (corr-k) & HR+LR (lbl) & HR+LR (corr-k) \\
                    \midrule
                    \multicolumn{7}{c}{\textit{Orbital and instrumental parameters}} \\
                    \midrule
                    $K_p$ (km/s) & $\mathcal{U}(0,\,240)$ & $192.80^{+1.08}_{-1.08}$ & \textemdash & \textemdash & $192.91^{+1.13}_{-1.12}$ & $193.01^{+1.12}_{-1.10}$ \\
                    RV offset (km/s) & $\mathcal{U}(-10,\,10)$ & $-7.29^{+0.69}_{-0.67}$ & \textemdash & \textemdash & $-7.35^{+0.70}_{-0.70}$ & $-7.42^{+0.68}_{-0.69}$ \\
                    $\log(\mathrm{SF})$ & $\mathcal{U}(-2,\,2)$ & $0.25^{+0.14}_{-0.12}$ & \textemdash & \textemdash & $0.04^{+0.03}_{-0.03}$ & $0.00^{+0.02}_{-0.02}$ \\
                    $\beta_{\mathrm{HR}}$ & $\mathcal{U}(0,\,999999)$ & $0.9920^{+0.0003}_{-0.0003}$ & \textemdash & \textemdash & $0.9920^{+0.0003}_{-0.0003}$ & $0.9920^{+0.0003}_{-0.0003}$ \\
                    $\beta_{\mathrm{LR}}$ & $\mathcal{U}(0,\,999999)$ & \textemdash & $0.9156^{+0.0565}_{-0.0502}$ & $0.9295^{+0.0579}_{-0.0528}$ & $0.9113^{+0.0549}_{-0.0510}$ & $1.0141^{+0.0627}_{-0.0578}$ \\
                    $R_p$ ($R_{\mathrm{J}}$) & $\mathcal{U}(1.089,\,1.331)$ & \textit{fixed} (1.21) & $1.31^{+0.01}_{-0.02}$ & \textit{fixed} (1.21) & $1.31^{+0.01}_{-0.01}$ & \textit{fixed} (1.21) \\
                    $\log_{10}(\omega_{\mathrm{rot}})$ (rad/day) & 0.66 & \textit{fixed} & \textemdash & \textemdash & \textit{fixed} & \textit{fixed} \\
                    $\log_{10}(f_{\mathrm{rot}})$ & 0.00 & \textit{fixed} & \textemdash & \textemdash & \textit{fixed} & \textit{fixed} \\
                    \midrule
                    \multicolumn{7}{c}{\textit{Pressure--temperature profile}} \\
                    \midrule
                    $T_0$ (K) & $\mathcal{U}(300,\,3000)$ & $1422^{+120}_{-160}$ & $1348^{+84}_{-59}$ & $1198^{+46}_{-44}$ & $1347^{+91}_{-59}$ & $1396^{+60}_{-34}$ \\
                    $\log_{10}(P_1)$ (bar) & $\mathcal{U}(-6,\,2)$ & $-2.97^{+1.81}_{-2.10}$ & $-4.17^{+1.29}_{-1.24}$ & $0.63^{+0.58}_{-0.47}$ & $-3.84^{+1.21}_{-1.33}$ & $-4.61^{+1.00}_{-0.94}$ \\
                    $\log_{10}(P_2)$ (bar) & $\mathcal{U}(-6,\,2)$ & $-5.27^{+0.98}_{-0.52}$ & $-5.85^{+0.18}_{-0.11}$ & $-2.07^{+2.75}_{-2.70}$ & $-5.84^{+0.17}_{-0.12}$ & $-5.97^{+0.05}_{-0.02}$ \\
                    $\log_{10}(P_3)$ (bar) & $\mathcal{U}(-6,\,2)$ & $1.02^{+0.66}_{-0.66}$ & $1.13^{+0.59}_{-0.62}$ & $1.42^{+0.41}_{-0.60}$ & $1.10^{+0.60}_{-0.62}$ & $1.16^{+0.56}_{-0.54}$ \\
                    $\alpha_1$ & $\mathcal{U}(0.5,\,3)$ & $1.45^{+1.03}_{-0.79}$ & $1.78^{+0.83}_{-0.83}$ & $0.51^{+0.01}_{-0.00}$ & $1.83^{+0.81}_{-0.82}$ & $1.75^{+0.85}_{-0.87}$ \\
                    $\alpha_2$ & $\mathcal{U}(0.5,\,3)$ & $0.55^{+0.08}_{-0.03}$ & $0.51^{+0.01}_{-0.01}$ & $1.73^{+0.86}_{-0.85}$ & $0.51^{+0.01}_{-0.01}$ & $0.50^{+0.00}_{-0.00}$ \\
                    \midrule
                    \multicolumn{7}{c}{\textit{Chemical abundances (free chemistry)}} \\
                    \midrule
                    $\mathrm{vmr}_{\mathrm{H_2}} / \mathrm{vmr}_{\mathrm{He}}$ (background gas) & 0.855/0.145 & \textit{fixed} & \textit{fixed} & \textit{fixed} & \textit{fixed} & \textit{fixed} \\
                    $\log_{10}(\mathrm{vmr}_{\mathrm{CH_4}})$ & $\mathcal{U}(-10,\,-1)$ & $<-6.22$ & \textemdash & \textemdash & \textemdash & \textemdash \\
                    $\log_{10}(\mathrm{vmr}_{\mathrm{CO}})$ & $\mathcal{U}(-10,\,-1)$ & $-3.64^{+0.23}_{-0.22}$ & $-3.63^{+0.36}_{-0.29}$ & $-3.80^{+0.40}_{-0.35}$ & $-3.71^{+0.17}_{-0.15}$ & $-3.74^{+0.16}_{-0.15}$ \\
                    $\log_{10}(\mathrm{vmr}_{\mathrm{CO_2}})$ & $\mathcal{U}(-10,\,-1)$ & \textemdash & $<-7.23$ & $<-7.04$ & $<-7.40$ & $<-7.50$ \\
                    $\log_{10}(\mathrm{vmr}_{\mathrm{H_2O}})$ & $\mathcal{U}(-10,\,-1)$ & $-3.85^{+0.13}_{-0.12}$ & $-3.88^{+0.20}_{-0.16}$ & $-3.67^{+0.23}_{-0.20}$ & $-3.94^{+0.09}_{-0.09}$ & $-3.89^{+0.09}_{-0.08}$ \\
                    $\log_{10}(\mathrm{vmr}_{\mathrm{H_2S}})$ & $\mathcal{U}(-10,\,-1)$ & $<-4.13$ & \textemdash & \textemdash & \textemdash & \textemdash \\
                    $\log_{10}(\mathrm{vmr}_{\mathrm{HCN}})$ & $\mathcal{U}(-10,\,-1)$ & $<-5.66$ & \textemdash & \textemdash & \textemdash & \textemdash \\
                    $\log_{10}(\mathrm{vmr}_{\mathrm{NH_3}})$ & $\mathcal{U}(-10,\,-1)$ & $<-6.24$ & \textemdash & \textemdash & \textemdash & \textemdash \\
                    \midrule
                    \multicolumn{7}{c}{\textit{Derived quantities}} \\
                    \midrule
                    C/O & derived & $0.62^{+0.09}_{-0.10}$ & $0.64^{+0.09}_{-0.09}$ & $0.43^{+0.11}_{-0.10}$ & $0.63^{+0.06}_{-0.06}$ & $0.58^{+0.06}_{-0.07}$ \\
                    $[(\mathrm{C+O})/\mathrm{H}]_{\odot}$ & derived & $-0.34^{+0.20}_{-0.18}$ & $-0.34^{+0.33}_{-0.25}$ & $-0.39^{+0.33}_{-0.27}$ & $-0.42^{+0.15}_{-0.13}$ & $-0.43^{+0.14}_{-0.13}$ \\
                    \midrule
                    \multicolumn{7}{c}{\textit{Model configuration}} \\
                    \midrule
                    Radiative transfer & \textemdash & petitRADTRANS & petitRADTRANS & petitRADTRANS & petitRADTRANS & petitRADTRANS \\
                    Radiation mode & \textemdash & Emission & Emission & Emission & Emission & Emission \\
                    Resolution regime & \textemdash & High & Low & Low & High+Low & High+Low \\
                    HR instrument & \textemdash & IGRINS & \textemdash & \textemdash & IGRINS & IGRINS \\
                    LR instrument & \textemdash & \textemdash & NIRSpec G395H & NIRSpec G395H & NIRSpec G395H & NIRSpec G395H \\
                    Chemistry & \textemdash & Free Chemistry & Free Chemistry & Free Chemistry & Free Chemistry & Free Chemistry \\
                    $P$--$T$ parameterization & \textemdash & Madhusudhan & Madhusudhan & Madhusudhan & Madhusudhan & Madhusudhan \\
                    Atmospheric layers & \textemdash & 100 & 100 & 100 & 100 & 100 \\
                    $\log_{10}(P)$ range (bar) & \textemdash & $[-7,\,2]$ & $[-7,\,2]$ & $[-7,\,2]$ & $[-7,\,2]$ & $[-7,\,2]$ \\
                    Continuum opacities & \textemdash & $\mathrm{H_2}$--$\mathrm{H_2}$, $\mathrm{H_2}$--$\mathrm{He}$ & $\mathrm{H_2}$--$\mathrm{H_2}$, $\mathrm{H_2}$--$\mathrm{He}$ & $\mathrm{H_2}$--$\mathrm{H_2}$, $\mathrm{H_2}$--$\mathrm{He}$ & $\mathrm{H_2}$--$\mathrm{H_2}$, $\mathrm{H_2}$--$\mathrm{He}$ & $\mathrm{H_2}$--$\mathrm{H_2}$, $\mathrm{H_2}$--$\mathrm{He}$ \\
                    lbl downsampling (HR / LR) & \textemdash & 4 / \textemdash & \textemdash / 10 & \textemdash / \textemdash & 4 / 10 & 4 / \textemdash \\
                    HR line lists reused at LR & \textemdash & \textemdash & yes & no & yes & no \\
                    Stellar spectrum (HR / LR) & \textemdash & Phoenix HR / \textemdash & \textemdash / Phoenix HR & \textemdash / Phoenix HR & Phoenix HR / Phoenix HR & Phoenix HR / Phoenix HR \\
                    Telluric removal & \textemdash & PCA (scikit-learn) & \textemdash & \textemdash & PCA (scikit-learn) & PCA (scikit-learn) \\
                    Model reprocessing & \textemdash & hard & hard & hard & hard & hard \\
                    MCMC sampler & \textemdash & Snooker & Snooker & Snooker & Snooker & Snooker \\
                    Max.\ steps & \textemdash & 100\,000 & 100\,000 & 100\,000 & 100\,000 & 100\,000 \\
                    Gelman--Rubin threshold & \textemdash & 1.01 & 1.01 & 1.01 & 1.01 & 1.01 \\
                    Random seed & \textemdash & 1604 & 1752 & 1604 & 1752 & 1604 \\
                    Free parameters & \textemdash & 16 & 11 & 10 & 15 & 14 \\
                    \bottomrule
                \end{tabular}
        \end{sidewaystable*}

        \clearpage
		
		\section{Appendix C: Software Repository}
            \label{ap:ap2}
            
            \texttt{GUIBRUSHR} is an open-source Python package (compatible with Python~3.10 and above) distributed under the GNU General Public License v3.0. The source code and installation instructions are hosted on the INAF GitLab repository at \url{https://www.ict.inaf.it/gitlab/guibrushr/guibrushr}; comprehensive documentation is available on ReadTheDocs at \url{https://guibrushr.readthedocs.io}; and the stable release can also be installed directly via PyPI (\url{https://pypi.org/project/guibrushr/}).

	\end{appendix}

\end{document}